\documentclass[aps,pra,twocolumn,superscriptaddress,longbibliography,nofootinbib]{revtex4-2}
\usepackage{amsmath,amssymb,bm}
\usepackage{graphicx}
\usepackage{xcolor}
\usepackage[colorlinks=true,linkcolor=blue!60!black,citecolor=blue!60!black,urlcolor=blue!60!black]{hyperref}
\usepackage{orcidlink}

\newcommand{\BR}{\mathrm{BR}}

\newcommand{\LF}{\mathrm{LF}}
\newcommand{\LFz}{\mathrm{LF}_0}

\newcommand{\PM}{\mathrm{PM}}
\begin{document}
\title{Reservoir Color beyond Local Sampling: \\
Finite-Linewidth Effects in Resonance Fluorescence}

\author{Anumita Mukhopadhyay\,\orcidlink{0009-0005-8434-8251}}
\email{anumitamukherjee455@gmail.com}
\affiliation{Center for Quantum Engineering, Research and
Education (CQuERE), TCG CREST, Salt Lake, Sector 5,
Kolkata 700091, India}
\affiliation{Academy of Scientific and Innovative Research
(AcSIR), Ghaziabad 201002, India}

\author{Sujay Mondal\,\orcidlink{0009-0005-2696-2405}}
\email{sujay.mondal.phy23@gm.rkmvu.ac.in}
\affiliation{Department of Physics, Ramakrishna Mission
Vivekananda Educational and Research Institute,
Belur Math, Howrah 711202, West Bengal, India}

\author{Siddhartha Dutta\,\orcidlink{0009-0006-5975-0350}}
\email{siddhartha.dutta.phy23@gm.rkmvu.ac.in}
\affiliation{Department of Physics, Ramakrishna Mission
Vivekananda Educational and Research Institute,
Belur Math, Howrah 711202, West Bengal, India}

\author{\\Abhijit Bandyopadhyay\,\orcidlink{0009-0009-4113-3356}}
\email{abhijit.phy@gm.rkmvu.ac.in}
\affiliation{Department of Physics, Ramakrishna Mission
Vivekananda Educational and Research Institute,
Belur Math, Howrah 711202, West Bengal, India}

\date{\today}

\begin{abstract}
Conventional Markovian descriptions of resonance fluorescence
in structured reservoirs neglect the variation of the reservoir
spectral density across individual fluorescence lines.
We investigate the consequences of this approximation for
a strongly driven two-level emitter coupled to a broadband
radiative background and a single lossy resonance. 
Motivated by second-order perturbation theory incorporating
broadband relaxation, we construct a linewidth-filtered
master equation that accounts for the spectral overlap
between the fluorescence lines and the reservoir resonance,
together with its coherent response near the drive frequency.
Comparison with an exact pseudomode benchmark shows that,
in the investigated regime of narrow resonances and weak
coherent coupling, the maximum spectral error decreases
from $32\%$ for conventional Redfield theory to $2\%$
for the filtered description. 
This improvement originates primarily from the corrected
dissipative coefficients rather than from enforcing complete
positivity.
The dependence of the Mollow sideband asymmetry on driving
strength provides an experimentally accessible means of
distinguishing the two descriptions.
Our results establish that substantial deviations from
conventional Markovian theory can arise from neglecting
finite-linewidth effects, without requiring the explicit
incorporation of environmental memory.
\end{abstract}

\maketitle
\section{Introduction}
\label{sec:intro}

Under strong near-resonant coherent driving, a two-level
emitter coupled to a spectrally flat electromagnetic reservoir
exhibits the Mollow triplet in its incoherent fluorescence
spectrum, with a central peak at the drive frequency
$\omega_L$ and two sidebands near $\omega_L\pm\Omega_R$,
where $\Omega_R$ is the generalized Rabi frequency
\cite{Mollow1969,CohenTannoudji1977,Carmichael1999}.
Following its early observation in atomic-beam experiments
\cite{Schuda1974,Wu1975}, the Mollow triplet has been observed
in superconducting circuits \cite{Astafiev2010} and
semiconductor quantum dots \cite{Flagg2009,Ulrich2011}.
In structured electromagnetic reservoirs, such as optical
cavities \cite{RoyHughes2011}, slow-light waveguides
\cite{RoyChoudhury2016}, plasmonic nanostructures
\cite{Ge2013}, photonic band-gap materials
\cite{FlorescuJohn2004}, and engineered circuit environments
\cite{Harrington2019,LiuHouck2017}, the reservoir spectral
density $J(\omega)$ can vary appreciably on the frequency
scale set by $\Omega_R$.
Consequently, the radiative channels associated with the
three dressed-transition frequencies may acquire different
dissipative coefficients and dispersive shifts
\cite{Lewenstein1988,Tanas2002}.
Cavity-induced redistribution of dressed-state populations
has also been demonstrated experimentally \cite{Zhu1988}.
We refer to this frequency selectivity as reservoir
\emph{color}.

A physically transparent realization of such a reservoir
is a driven emitter inside an open optical cavity
[Fig.~\ref{fig:setup}(a)].
The emitter couples coherently to a selected cavity mode
with strength $g$ and radiates into the remaining
electromagnetic vacuum modes, which provide an approximately
spectrally flat background characterized by the spontaneous-emission
rate $\gamma_0$.
Radiative relaxation into the broadband reservoir gives rise
to finite fluorescence linewidths even in the absence of
emitter--cavity coupling.
The cavity resonance itself acquires a finite linewidth
$\kappa$ owing to photon loss, with its resonance frequency
tunable relative to the Mollow transition frequencies.
The relative magnitudes of the fluorescence and cavity
linewidths thus determine the extent to which the reservoir
spectral density varies across individual fluorescence lines.

Conventional frequency-resolved Born--Markov theory
incorporates reservoir color through dissipative coefficients
determined by $J(\omega)$ at the unperturbed dressed-transition
frequencies \cite{Lewenstein1988,Kowalewska2001,Tanas2002},
with the fluorescence spectrum obtained using the quantum
regression theorem (QRT) \cite{Lax1963,Carmichael1999}.
Discrepancies with exact calculations or experiments may
indicate environmental memory \cite{Wodkiewicz1979,McCutcheon2016},
but may also arise from approximations in the reduced
description. These include the lack of guaranteed complete
positivity of the nonsecular Redfield equation
\cite{FlemingCummings2011,HartmannStrunz2020} and the restricted
validity of the secular approximation, which have motivated
completely positive nonsecular master equations
\cite{Davidovic2020,Trushechkin2021,Mozgunov2020,NathanRudner2020}.
A distinct approximation, central to this work, is the
evaluation of $J(\omega)$ at a single frequency for each
radiative channel, which we call \emph{local sampling}
\cite{Florescu2004laser}.
For a narrow resonance centered on a fluorescence line,
this prescription can overestimate the effective coupling
by neglecting its variation across the line.
Since narrowing a reservoir resonance also prolongs its
correlation time, it is important to distinguish the
consequences of these two effects.

Finite-linewidth effects are well established in cavity QED.
For a spectrally broadened emitter resonant with a cavity,
the weak-coupling Purcell enhancement, i.e., the cavity-induced
enhancement of spontaneous emission relative to the bare
emitter decay, is governed by an effective quality factor
$Q_{\rm eff}^{-1}=Q_{\rm cav}^{-1}+Q_{\rm em}^{-1}$
\cite{vanExter1996,GerardGayral1999}.
The corresponding incoherent excitation-transfer rate is
$4g^2/(\kappa+\gamma+2\gamma^*)$, where $\gamma$ and
$\gamma^*$ are the emitter population decay and
pure-dephasing rates, respectively
\cite{Auffeves2009,Auffeves2010,Grange2015}.
Both expressions reflect the spectral overlap of the
emitter and cavity resonance.
Linewidth-dependent coupling and related approaches to
reduced dynamics have been investigated in
Refs.~\cite{Carmichael1989,SchallerBrandes2008,Kirsanskas2018,
Zhang1998,ReiterSorensen2012}.
In resonance fluorescence, a nonlinear dependence of the
Mollow sideband linewidths on excitation power has been
observed upon tuning a sideband through a strongly coupled
cavity resonance \cite{Kim2014}.

Here we extend the spectral-overlap approach to the three
dressed-state radiative channels of a driven two-level emitter.
For a single lossy resonance on a broadband radiative
background, an exact pseudomode representation provides a
benchmark within the adopted reservoir model
\cite{Garraway1997a,Garraway1997b,Tamascelli2018}.
In particular, narrowing the resonance at fixed peak spectral
density enhances frequency selectivity across a fluorescence
line and prolongs reservoir correlations while reducing the
integrated spectral weight and bare coherent coupling.
This parameter path permits an assessment of finite-linewidth
effects without entering the strong coherent-coupling regime.

Second-order perturbation theory with broadband relaxation
included provides a microscopic basis for linewidth-filtered
coefficients and a coherent mean-field correction near the
drive frequency.
We construct a nonsecular, completely positive emitter-only
master equation using these coefficients.
Comparison with the Redfield equation, its completely positive
variant, and the exact benchmark establishes that correcting
the dissipative coefficients is the primary source of spectral
improvement: in the investigated narrow-resonance,
weak-coupling regime, the filtered description has an error
of at most $2\%$, compared with Redfield errors reaching
$32\%$.
We examine both the redistribution of dressed-state
populations and the limitations of the filtered description
for detailed line shapes, and identify the drive-strength
dependence of Mollow sideband asymmetry as an experimentally
accessible test.
Our results demonstrate that substantial spectral discrepancies
of conventional Markovian descriptions can arise from
neglecting finite-linewidth effects, without requiring an
explicit dynamical representation of environmental memory
to reproduce the corresponding spectral features.

The remainder of this paper is organized as follows.
Section~\ref{sec:model} introduces the physical model,
Sec.~\ref{sec:theory} develops the master equations,
and Sec.~\ref{sec:observables} defines the spectral
diagnostics.
The numerical results are presented in
Sec.~\ref{sec:results} and discussed in
Sec.~\ref{sec:discussion}. 

\section{Model}
\label{sec:model}
\subsection{Driven emitter and structured reservoir}
\label{sec:reservoir}

\begin{figure*}[t]
\centering
\includegraphics[width=405pt]{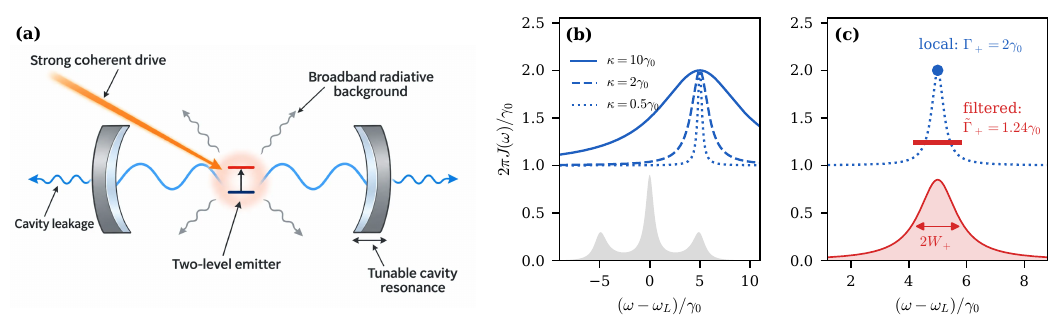}
\caption{
(a) Coherently driven two-level emitter coupled to a
tunable lossy cavity mode of frequency $\omega_c$,
linewidth $\kappa$, and coupling strength $g$, and to
a broadband radiative background with decay rate
$\gamma_0$.
(b) Reservoir spectral density for different resonance
linewidths at fixed peak spectral-density scale
$4g^2/\kappa=\gamma_0$, with $\Delta=0$ and
$\Delta_c=\Omega=5\gamma_0$.
The shaded profile represents the rescaled Mollow triplet
of a spectrally flat reservoir.
(c) Local and linewidth-filtered sampling of the upper
sideband for $\kappa=0.5\gamma_0$.
Local sampling evaluates the spectral density at the
transition frequency, whereas linewidth filtering averages
it over a reference line profile of HWHM $W_+$.
}
\label{fig:setup}
\end{figure*}

We consider a two-level emitter with ground state $|g\rangle$,
excited state $|e\rangle$, and transition frequency $\omega_0$,
driven by a coherent field of frequency $\omega_L$ and Rabi
frequency $\Omega$ [Fig.~\ref{fig:setup}(a)].
Absorbing the phase of the drive coupling into the emitter
basis states, the emitter Hamiltonian in the frame rotating
at $\omega_L$ and within the rotating-wave approximation
(RWA) reads ($\hbar=1$)
\begin{eqnarray}
H_S
&=&
\frac{\Delta}{2}\sigma_z+\frac{\Omega}{2}\sigma_x,
\label{eq:HS}
\end{eqnarray}
where $\Delta=\omega_0-\omega_L$ is the emitter--drive detuning,
$\sigma_z=|e\rangle\langle e|-|g\rangle\langle g|$, and
$\sigma_x=\sigma_++\sigma_-$, with
$\sigma_-=|g\rangle\langle e|$ and
$\sigma_+=\sigma_-^\dagger$.

The electromagnetic reservoir comprises bosonic modes of
frequencies $\omega_k$ and is initially in the vacuum state
$|0_B\rangle$, uncorrelated with the emitter.
In the rotating frame, the reservoir Hamiltonian and the
emitter--reservoir interaction Hamiltonian, within the
electric-dipole approximation and the RWA, are
\begin{eqnarray}
H_B
&=&
\sum_k(\omega_k-\omega_L)a_k^\dagger a_k,
\label{eq:HB}\\
H_{SB}
&=&
\sigma_+B+\sigma_-B^\dagger,
\qquad
B=\sum_k g_k a_k,
\label{eq:HSB}
\end{eqnarray}
where $a_k$ is the annihilation operator of reservoir mode
$k$ and $g_k$ is the corresponding emitter--mode coupling
coefficient.

The frequency-resolved emitter--reservoir coupling is
characterized by the spectral density
\begin{eqnarray}
J(\omega)
&=&
\sum_k|g_k|^2\delta(\omega-\omega_k).
\label{eq:J_definition}
\end{eqnarray}
Owing to the Gaussian nature of the reservoir and its linear
coupling to the emitter, the reservoir influence is fully
determined by the vacuum correlation function
\begin{eqnarray}
\bar C(\tau)
&=&
\langle0_B|B(\tau)B^\dagger(0)|0_B\rangle
\nonumber\\
&=&
\int_0^\infty d\omega\,J(\omega)
e^{-i(\omega-\omega_L)\tau},
\label{eq:C}
\end{eqnarray}
where $B(\tau)=e^{iH_B\tau}Be^{-iH_B\tau}$.

To investigate finite-linewidth effects in a structured
reservoir, we consider a single lossy resonance, such as
a damped cavity mode, superimposed on a broadband radiative
background \cite{Garraway1997a,Garraway1997b}.
The spectral density is modeled as
\begin{eqnarray}
J(\omega)
&=&
\frac{\gamma_0}{2\pi}+J_{\rm cav}(\omega),
\nonumber\\
J_{\rm cav}(\omega)
&=&
\frac{g^2}{\pi}
\frac{\kappa/2}
{(\omega-\omega_c)^2+(\kappa/2)^2},
\label{eq:J}
\end{eqnarray}
where $\gamma_0$ is the radiative decay rate into the
broadband background, $\omega_c$ is the resonance frequency,
$\kappa$ is the resonance linewidth [full width at half
maximum (FWHM)], and $g$ is the bare emitter--resonance
coupling strength.

In the optical regime, where $\omega_L$ and $\omega_c$
greatly exceed the relevant Rabi, coupling, detuning, and
decay scales, we adopt a wide-band approximation in which
the frequency integral in Eq.~\eqref{eq:C} is extended
over the entire real axis \cite{Pleasance2020}.
For the Lorentzian contribution, the relative spectral
weight introduced by this extension is of order
$\kappa/\omega_c$, whereas the extension of the broadband
contribution corresponds to a delta-correlated reservoir.
Equation~\eqref{eq:C} then yields
\begin{eqnarray}
\bar C(\tau)
&=&
\gamma_0\delta(\tau)
+
g^2e^{-\kappa|\tau|/2-i\Delta_c\tau},
\label{eq:Cbar}
\end{eqnarray}
where $\Delta_c=\omega_c-\omega_L$ is the resonance--drive
detuning.
The broadband contribution is memoryless, with its associated
frequency renormalization absorbed into $\omega_0$, whereas
the Lorentzian contribution exhibits a finite correlation
time $\tau_B=2/\kappa$.

Within the same approximation, the peak spectral-density
scale and integrated spectral weight of the Lorentzian
contribution are, respectively,
\begin{eqnarray}
2\pi J_{\rm cav}(\omega_c)
=
\frac{4g^2}{\kappa}\,,\quad 
\int_{-\infty}^{\infty}d\omega\,J_{\rm cav}(\omega)
=
g^2.
\label{eq:resonance_weight}
\end{eqnarray}
The former gives the additional spontaneous-emission rate
of an undriven emitter resonant with the cavity in the
weak-coupling, broad-cavity limit \cite{Purcell1946}.
Narrowing the resonance at fixed $4g^2/\kappa$ therefore
prolongs its correlation time while reducing its integrated
spectral weight in proportion to $\kappa$
[Fig.~\ref{fig:setup}(b)].

%

\subsection{Dressed-state transition channels}
\label{sec:dressed}

To resolve the emitter--reservoir interaction into distinct
radiative channels, we diagonalize the driven-emitter
Hamiltonian $H_S$ in Eq.~\eqref{eq:HS}.
Its dressed eigenstates
$|+\rangle=c|e\rangle+s|g\rangle$ and
$|-\rangle=-s|e\rangle+c|g\rangle$
satisfy $H_S|\pm\rangle=\pm(\Omega_R/2)|\pm\rangle$,
where $\Omega_R=\sqrt{\Omega^2+\Delta^2}$ is the generalized
Rabi frequency, $c=\cos(\theta/2)$, and $s=\sin(\theta/2)$,
with the mixing angle $\theta\in[0,\pi]$ defined by
\begin{eqnarray}
\cos\theta=\frac{\Delta}{\Omega_R},
\qquad
\sin\theta=\frac{\Omega}{\Omega_R}.
\label{eq:mixing_angle}
\end{eqnarray}
In the dressed basis, the emitter lowering operator entering
Eq.~\eqref{eq:HSB} decomposes as
\begin{eqnarray}
\sigma_-&=&A_0+A_-+A_+,
\label{eq:sigma_decomposition}
\end{eqnarray}
where
\begin{eqnarray}
A_0
&=&
sc\left(|+\rangle\langle+|-|-\rangle\langle-|\right),
\nonumber\\
A_-
&=&
-s^2|+\rangle\langle-|,\qquad
A_+=c^2|-\rangle\langle+|
\label{eq:Aalpha}
\end{eqnarray}
are eigenoperators of $H_S$, satisfying
$[H_S,A_\alpha]=-\nu_\alpha A_\alpha$, with
$\nu_0=0$ and $\nu_\pm=\pm\Omega_R$.
The interaction-picture lowering operator therefore reads
\begin{eqnarray}
\sigma_-^{(I)}(t)
&=&
e^{iH_St}\sigma_-e^{-iH_St}
=
\sum_{\alpha=0,-,+}A_\alpha e^{-i\nu_\alpha t}.
\label{eq:sigma_interaction}
\end{eqnarray}
Restoring the laboratory-frame phase identifies three
unperturbed radiative transition frequencies
$\omega_L+\nu_\alpha$.
The operator $A_0$ describes branch-preserving transitions,
whereas $A_-$ and $A_+$ describe transitions between
opposite dressed-state branches, giving rise to the lower
and upper Mollow sidebands, respectively
\cite{Mollow1969,CohenTannoudji1977}.
This operator decomposition is exact and does not invoke
the secular approximation.

The coupling of the reservoir resonance to an individual
dressed transition is weighted by the corresponding
matrix element of $\sigma_-$.
For the upper-sideband transition, the effective coherent
coupling strength is
\begin{eqnarray}
g_+
&\equiv&
g|\langle-|\sigma_-|+\rangle|
=
gc^2
=
\frac{g}{2}
\left(1+\frac{\Delta}{\Omega_R}\right),
\label{eq:dressed_coupling}
\end{eqnarray}
which reduces to $g/2$ for resonant driving ($\Delta=0$).

\subsection{Linewidth and coupling scales}
\label{sec:parameters}

The finite decay times of dipole correlations give rise
to finite fluorescence linewidths.
We denote by $W_\alpha$ the reference half-width at half
maximum (HWHM) associated with radiative channel
$\alpha\in\{0,-,+\}$. 
Within the secular approximation, the reference linewidths
for a spectrally flat reservoir are
\begin{eqnarray}
W_0^{(0)}
&=&
\gamma_0(c^4+s^4),
\nonumber\\
W_\pm^{(0)}
&=&
\frac{W_0^{(0)}}{2}+2\gamma_0s^2c^2.
\label{eq:flat_widths}
\end{eqnarray}
For resonant driving ($\Delta=0$), these expressions
recover the strong-driving Mollow linewidths
\cite{Mollow1969,Carmichael1999},
\begin{eqnarray}
W_0^{(0)}=\frac{\gamma_0}{2},
\qquad
W_\pm^{(0)}=\frac{3\gamma_0}{4}.
\label{eq:free_space_widths}
\end{eqnarray} 
To characterize the frequency selectivity of the reservoir
across an individual fluorescence line, we introduce the
dimensionless spectral-resolution parameter
\begin{eqnarray}
\mu_\alpha
&\equiv&
\frac{2W_\alpha}{\kappa}
=
W_\alpha\tau_B,
\label{eq:mu}
\end{eqnarray}
which compares the fluorescence linewidth with that of the
reservoir resonance.
For $\mu_\alpha\ll1$, the spectral density varies weakly
across the characteristic fluorescence linewidth, whereas
for $\mu_\alpha\gtrsim1$, its variation may become appreciable
when the fluorescence line overlaps the reservoir resonance.

Throughout most of this work, we consider a resonance tuned
to the unperturbed upper Mollow sideband
($\Delta_c=\Omega_R$) and write $\mu\equiv\mu_+$.
To characterize the competition between coherent
emitter--resonance coupling and dissipative relaxation,
we introduce the coupling-to-loss parameter
\begin{eqnarray}
\Lambda
&\equiv&
\frac{2g}{\kappa/2+W_+},
\label{eq:Lambda}
\end{eqnarray}
which compares the bare coherent coupling scale $2g$ with
the combined coherence decay scale $\kappa/2+W_+$.
The corresponding ratio for the upper-sideband transition
is $c^2\Lambda$, as follows from the dressed coupling
$g_+=gc^2$ in Eq.~\eqref{eq:dressed_coupling}.
These ratios characterize the relative importance of
coherent coupling and dissipation without defining a
universal threshold for resolved spectral splitting.
Unless otherwise stated, the reference linewidths entering
Eqs.~\eqref{eq:mu} and \eqref{eq:Lambda} are the
self-consistent linewidths of the filtered description (LF)
introduced in Sec.~\ref{sec:M2}.
The corresponding parameters serve as physical diagnostics
rather than independent bare control variables.

The physical distinction between $\mu$ and $\Lambda$
becomes particularly transparent when the reservoir
resonance is narrowed at fixed peak spectral-density
scale $4g^2/\kappa$.
Along this parameter path, $g\propto\sqrt{\kappa}$,
and, provided that $W_+$ remains finite and nonzero,
the narrow-resonance limit yields
\begin{eqnarray}
\mu\rightarrow\infty,
\qquad
\Lambda\rightarrow0.
\label{eq:narrow_limit}
\end{eqnarray}
Thus, pronounced frequency selectivity across an individual
fluorescence line and long reservoir correlation times need
not be accompanied by strong coherent emitter--resonance
coupling relative to dissipation.
This regime is particularly suitable for assessing
finite-linewidth corrections to conventional local sampling.

\section{Master equations}
\label{sec:theory}
\subsection{Exact pseudomode benchmark} 
\label{sec:PM}

To assess the accuracy of the emitter-only descriptions,
we employ the pseudomode representation, which replaces
the Lorentzian reservoir contribution in Eq.~\eqref{eq:J}
by an auxiliary bosonic mode coupled to a memoryless
reservoir
\cite{Garraway1997a,Garraway1997b,Tamascelli2018,Pleasance2020}.
Within the adopted wide-band approximation, this
representation is exact for a single pseudomode of
frequency $\omega_c$, coherently coupled to the emitter
with strength $g$ and damped at the photon-number decay
rate $\kappa$.

In the frame rotating at $\omega_L$, the joint density
operator $\varrho$ of the emitter and pseudomode obeys
\begin{eqnarray}
\dot{\varrho}
&=&
\mathcal{L}_{\rm PM}\varrho
\nonumber\\
&=&
-i[H_{\rm PM},\varrho]
+
\kappa\mathcal{D}[b]\varrho
+
\gamma_0\mathcal{D}[\sigma_-]\varrho,
\label{eq:PM}
\end{eqnarray}
where
\begin{eqnarray}
H_{\rm PM}
&=&
H_S+\Delta_c b^\dagger b
+
g(\sigma_+b+\sigma_-b^\dagger),
\label{eq:HPM}
\end{eqnarray}
and $b$ is the pseudomode annihilation operator. 
Here and throughout, the Lindblad dissipator is defined by
\begin{eqnarray}
\mathcal{D}[L]\rho
&=&
L\rho L^\dagger
-\frac{1}{2}\{L^\dagger L,\rho\},
\label{eq:dissipator}
\end{eqnarray}
with $L$ the jump operator and $\rho$ the density operator
on the corresponding Hilbert space. 
For the initially factorized state
$\varrho(0)=\rho(0)\otimes|0_b\rangle\langle0_b|$,
the reduced emitter state is obtained as
$\rho(t)=\operatorname{Tr}_b\varrho(t)$.

The pseudomode reproduces the Lorentzian reservoir
correlations in Eq.~\eqref{eq:Cbar}, thereby retaining
environmental memory and coherent emitter--resonance
exchange nonperturbatively.
Although the reduced emitter dynamics need not be
Markovian, the enlarged system evolves according to a
time-independent Lindblad generator, permitting the
exact evaluation of emitter two-time correlation functions
using the QRT within the adopted reservoir model
\cite{Tamascelli2018,Smirne2022}. 
We denote this description by PM and use it as the
nonperturbative reference for the emitter-only master
equations developed below. 

\subsection{Local sampling: Redfield equation and its completely
positive variant}
\label{sec:local}

Within the Born--Markov approximation, the reservoir-induced
coefficients are determined by the one-sided Fourier
transforms of the correlation function in Eq.~\eqref{eq:Cbar}
at the dressed-transition frequencies in the rotating frame
\cite{BreuerPetruccione},
\begin{eqnarray}
K_\alpha
&=&
\int_0^\infty d\tau\,\bar C(\tau)e^{i\nu_\alpha\tau}
\nonumber\\
&=&
\frac{\gamma_0}{2}
+
\frac{g^2}{\kappa/2+i(\Delta_c-\nu_\alpha)}.
\label{eq:K}
\end{eqnarray}
Here, the broadband contribution $\gamma_0/2$ follows
from the symmetric boundary convention for the delta
function.
Writing $K_\alpha=\Gamma_\alpha/2+iS_\alpha$, we identify
$\Gamma_\alpha$ and $S_\alpha$ as the dissipative and
dispersive coefficients, respectively.
In particular,
\begin{eqnarray}
\Gamma_\alpha
&\equiv&
2\operatorname{Re}K_\alpha
=
2\pi J(\omega_L+\nu_\alpha),
\label{eq:rates}
\end{eqnarray}
so that each radiative channel samples the reservoir
spectral density at its unperturbed transition frequency.

Retaining all cross-channel terms yields the nonsecular
Born--Markov (Redfield) equation, denoted BR,
\begin{eqnarray}
\dot{\rho}
&=&
-i[H_S,\rho]
\nonumber\\
&&+
\sum_\alpha
\left(
K_\alpha[A_\alpha\rho,\sigma_+]
+
K_\alpha^*[\sigma_-,\rho A_\alpha^\dagger]
\right).
\label{eq:Redfield}
\end{eqnarray}
The corresponding generator can equivalently be written
in the form
\begin{eqnarray}
\dot{\rho}
&=&
-i[H_S+H_{\rm LS},\rho]
\nonumber\\
&&+
\sum_{\alpha,\beta}R_{\alpha\beta}
\left(
A_\alpha\rho A_\beta^\dagger
-\frac{1}{2}\{A_\beta^\dagger A_\alpha,\rho\}
\right),
\label{eq:Redfield_GKSL}
\end{eqnarray}
where the Hermitian dissipative coefficient matrix is
given by
\begin{eqnarray}
R_{\alpha\beta}
&=&
K_\alpha+K_\beta^*
=
\frac{\Gamma_\alpha+\Gamma_\beta}{2}
+i(S_\alpha-S_\beta),
\label{eq:R}
\end{eqnarray}
and the reservoir-induced Hamiltonian contribution is
\begin{eqnarray}
H_{\rm LS}
&=&
\sum_{\alpha,\beta}
\left[
\frac{S_\alpha+S_\beta}{2}
-\frac{i}{4}(\Gamma_\alpha-\Gamma_\beta)
\right]
A_\beta^\dagger A_\alpha.
\label{eq:HLS}
\end{eqnarray}
For $\Omega>0$, the operators $A_\alpha$ form a linearly
independent traceless operator basis.
Complete positivity of the dynamical semigroup therefore
requires $R$ to be positive semidefinite
\cite{GKS1976,Lindblad1976}.
However, its $2\times2$ principal minors satisfy
\begin{eqnarray}
R_{\alpha\alpha}R_{\beta\beta}
-|R_{\alpha\beta}|^2
&=&
-\frac{1}{4}(\Gamma_\alpha-\Gamma_\beta)^2
\nonumber\\
&&
-(S_\alpha-S_\beta)^2
\leq0.
\label{eq:minor}
\end{eqnarray}
Consequently, whenever two radiative channels have different
dissipative or dispersive coefficients, the Redfield generator
does not generate a completely positive semigroup.

To assess the influence of this limitation independently
of linewidth filtering, we employ a completely positive
variant based on the geometric-arithmetic construction
\cite{Davidovic2020}, in which $R_{\alpha\beta}$ is replaced
by the positive-semidefinite rank-one matrix
\begin{eqnarray}
R_{\alpha\beta}^{\rm GA}
&=&
\sqrt{\Gamma_\alpha\Gamma_\beta}.
\label{eq:RGA}
\end{eqnarray}
Retaining the full reservoir-induced Hamiltonian
$H_{\rm LS}$ in Eq.~\eqref{eq:HLS}, the resulting master
equation, denoted GA, reads
\begin{eqnarray}
\dot{\rho}
&=&
-i[H_S+H_{\rm LS},\rho]
+
\mathcal{D}[L_{\rm GA}]\rho,
\nonumber\\
L_{\rm GA}
&=&
\sum_\alpha\sqrt{\Gamma_\alpha}\,A_\alpha,
\label{eq:GA}
\end{eqnarray}
The GA description thus retains cross-channel
contributions and the local-sampling coefficients of BR,
while ensuring completely positive and trace-preserving
dynamics, with the dissipator defined in
Eq.~\eqref{eq:dissipator}. 

In the absence of the structured reservoir contribution
($g=0$), one has $\Gamma_\alpha=\gamma_0$ and $S_\alpha=0$
for all $\alpha$.
Both BR and GA then reduce to the optical Bloch equation
(OBE),
\begin{eqnarray}
\dot{\rho}
=
\mathcal{L}_{\rm OBE}\rho
&=&
-i[H_S,\rho]
+
\gamma_0\mathcal{D}[\sigma_-]\rho,
\label{eq:OBE}
\end{eqnarray}
which serves as the spectrally flat background reference.

\subsection{Linewidth-filtered description}
\label{sec:M2}

To account for the variation of the reservoir spectral
density across finite fluorescence linewidths, we introduce
a linewidth-filtered prescription in which $J(\omega)$
is averaged over a normalized Lorentzian reference profile
\begin{eqnarray}
\ell_{W_\alpha}(x)
&=&
\frac{1}{\pi}\frac{W_\alpha}{x^2+W_\alpha^2},
\label{eq:line_profile}
\end{eqnarray}
centered at the corresponding dressed-transition frequency
$\omega_L+\nu_\alpha$.
Within the adopted wide-band approximation, the filtered
dissipative coefficients are defined as
\begin{eqnarray}
\tilde{\Gamma}_\alpha
&=&
2\pi\int_{-\infty}^{\infty}d\omega\,
J(\omega)
\ell_{W_\alpha}(\omega-\omega_L-\nu_\alpha).
\label{eq:filter}
\end{eqnarray}
Unlike local sampling, this prescription accounts for the
spectral overlap between the reservoir resonance and the
finite-width fluorescence line.

Since the Fourier transform of $\ell_{W_\alpha}(x)$ is
$e^{-W_\alpha|\tau|}$, the spectral averaging in
Eq.~\eqref{eq:filter} is equivalent to introducing an
exponential damping factor into the correlation integral
in Eq.~\eqref{eq:K}.
We accordingly define the filtered complex coefficients
\begin{eqnarray}
\tilde K_\alpha
&\equiv&
\int_0^\infty d\tau\,
\bar C(\tau)e^{(i\nu_\alpha-W_\alpha)\tau}
\nonumber\\
&=&
\frac{\gamma_0}{2}
+
\frac{g^2}
{\kappa/2+W_\alpha+i(\Delta_c-\nu_\alpha)},
\label{eq:Kt}
\end{eqnarray}
where $\tilde{\Gamma}_\alpha=2\operatorname{Re}\tilde K_\alpha$
and $\tilde S_\alpha=\operatorname{Im}\tilde K_\alpha$
are the filtered dissipative and dispersive coefficients,
respectively.
Owing to the convolution property of Lorentzian profiles,
this prescription yields an effective overlap linewidth
$\kappa+2W_\alpha$, while preserving the integrated spectral
weight $g^2$ of the Lorentzian contribution for fixed
$W_\alpha$.

For a resonance centered at the dressed-transition
frequency ($\Delta_c=\nu_\alpha$), Eq.~\eqref{eq:Kt}
reduces to
\begin{eqnarray}
\tilde{\Gamma}_\alpha-\gamma_0
&=&
\frac{4g^2}{\kappa+2W_\alpha}
=
\frac{4g^2/\kappa}{1+\mu_\alpha}.
\label{eq:reduction}
\end{eqnarray}
The resonance-induced enhancement is thus reduced relative
to local sampling by the factor $(1+\mu_\alpha)^{-1}$
[Fig.~\ref{fig:setup}(c)].
This correction is analogous to the finite-linewidth
reduction of Purcell enhancement and incoherent
emitter--cavity excitation transfer
\cite{vanExter1996,GerardGayral1999,Auffeves2009,
Auffeves2010,Grange2015}.
Here, however, the relevant linewidths originate from the
decay of dressed-state correlations.
Away from resonance, linewidth filtering may either
increase or decrease the dissipative coefficient,
depending on the spectral overlap.

The linewidth-filtered model, denoted LF, is obtained by
replacing the local-sampling coefficients of the
geometric-arithmetic master equation with their filtered
counterparts,
\begin{eqnarray}
\dot{\rho}
&=&
-i[H_S+\tilde H_{\rm LS},\rho]
+
\mathcal{D}[\tilde L_{\rm GA}]\rho,
\nonumber\\
\tilde L_{\rm GA}
&=&
\sum_\alpha\sqrt{\tilde{\Gamma}_\alpha}\,A_\alpha,
\label{eq:M2_master}
\end{eqnarray}
where $\tilde H_{\rm LS}$ is obtained from Eq.~\eqref{eq:HLS}
by the substitutions
$\Gamma_\alpha\rightarrow\tilde{\Gamma}_\alpha$ and
$S_\alpha\rightarrow\tilde S_\alpha$.
Since $\tilde{\Gamma}_\alpha\geq0$, LF retains the Lindblad
structure of GA.
Comparison between the two descriptions therefore isolates
the effect of linewidth filtering without altering the
structure of the reduced generator.

The reference linewidths are determined from an auxiliary
secular master equation constructed using the filtered
coefficients.
The relaxation rate of the dressed-state population
difference determines $W_0$, whereas the decay rate of
the dressed-state coherences determines $W_\pm$.
Explicitly,
\begin{eqnarray}
W_0
&=&
\tilde{\Gamma}_+c^4+\tilde{\Gamma}_-s^4,
\nonumber\\
W_\pm
&=&
\frac{W_0}{2}+2\tilde{\Gamma}_0s^2c^2.
\label{eq:W}
\end{eqnarray}
Equations~\eqref{eq:Kt} and \eqref{eq:W} constitute a
self-consistent system, which we solve numerically by
fixed-point iteration without introducing additional
fitting parameters.

To assess the role of self-consistency, we also consider
a variant, denoted $\LFz$, with the reference linewidths
fixed at their flat-reservoir values $W_\alpha^{(0)}$
[Eq.~\eqref{eq:flat_widths}]. 

For $W_\alpha/\kappa\ll1$, the filtered coefficients
approach their local-sampling counterparts, and LF reduces
to GA to leading order in $W_\alpha/\kappa$.
In the opposite limit, $\kappa\rightarrow0$ at fixed
peak spectral-density scale $4g^2/\kappa$, the integrated
spectral weight decreases as $g^2\propto\kappa$.
Provided that the reference linewidths remain finite and
nonzero, $\tilde K_\alpha\rightarrow\gamma_0/2$, and LF
approaches the background optical Bloch equation
\eqref{eq:OBE}.
By contrast, local sampling retains a finite dissipative
enhancement for a transition satisfying
$\Delta_c=\nu_\alpha$, despite the vanishing integrated
spectral weight of the resonance. 

\subsection{Microscopic origin of linewidth filtering}
\label{sec:derivation}

A microscopic justification of the linewidth-filtered
coefficients can be obtained by treating the
emitter--resonance coupling $g$ perturbatively while
retaining the broadband relaxation in the unperturbed
emitter dynamics.
To this end, we expand the reduced stationary state
of the pseudomode model [Eq.~\eqref{eq:PM}] as
$\rho_{\rm ss}=\rho_0+\rho^{(2)}+O(g^4)$
at fixed $\kappa>0$, where $\rho_0$ is the stationary
state of the optical Bloch equation,
$\mathcal{L}_{\rm OBE}\rho_0=0$, and $\rho^{(2)}$
is the second-order correction.
Eliminating the first-order emitter--pseudomode coherences
yields
\begin{eqnarray}
\mathcal{L}_{\rm OBE}\rho^{(2)}
&=&
-\mathcal{K}\rho_0,
\label{eq:rho2}
\end{eqnarray}
with $\operatorname{Tr}\rho^{(2)}=0$, where the
stationary-state kernel is given by
\begin{eqnarray}
\mathcal{K}\rho
&=&
g^2\int_0^\infty d\tau\,
e^{-(\kappa/2+i\Delta_c)\tau}
\nonumber\\
&&\times
\left[
e^{\mathcal{L}_{\rm OBE}\tau}(\sigma_-\rho),
\sigma_+
\right]
+\mathrm{H.c.}
\label{eq:Kkernel}
\end{eqnarray}
for Hermitian $\rho$ (Appendix~\ref{app:perturbative}).
Unlike conventional local sampling, this construction
retains the background-damped emitter propagator
$e^{\mathcal{L}_{\rm OBE}\tau}$, thereby accounting
for the finite decay times of the emitter correlations.

In the resolved-triplet regime ($\Omega_R\gg\gamma_0$),
the nonstationary modes of $\mathcal{L}_{\rm OBE}$
are approximately associated with the three dressed-state
radiative channels.
Separating the stationary mean dipole from its fluctuations
gives
\begin{eqnarray}
e^{\mathcal{L}_{\rm OBE}\tau}(\sigma_-\rho_0)
&\simeq&
m\rho_0
\nonumber\\
&&+
\sum_\alpha
e^{(i\nu_\alpha-W_\alpha^{(0)})\tau}
(A_\alpha-m_\alpha)\rho_0,
\label{eq:OBE_modes}
\end{eqnarray}
where $m_\alpha=\langle A_\alpha\rangle_0$,
$m=\langle\sigma_-\rangle_0=\sum_\alpha m_\alpha$,
and $\langle\cdot\rangle_0$ denotes expectation values
in $\rho_0$.
Substitution into Eq.~\eqref{eq:Kkernel} yields the
structured-reservoir coefficients
\begin{eqnarray}
q_\alpha
&=&
\frac{g^2}
{\kappa/2+W_\alpha^{(0)}
+i(\Delta_c-\nu_\alpha)}
\nonumber\\
&=&
\left.
\tilde K_\alpha
\right|_{W_\alpha=W_\alpha^{(0)}}
-\frac{\gamma_0}{2}.
\label{eq:perturbative_coefficients}
\end{eqnarray}
The linewidth-filtered coefficients introduced in
Eq.~\eqref{eq:Kt} thus emerge from the finite decay times
of the dipole fluctuations under the broadband-damped
emitter dynamics.

By contrast, the stationary mean dipole does not decay
in the rotating frame and excites a coherent field in
the pseudomode at the drive frequency without linewidth
suppression.
Approximating the subtraction of the mean contributions
from the filtered channels by that associated with the
central-frequency channel leads to the coherent
mean-field correction (Appendix~\ref{app:perturbative})
\begin{eqnarray}
H_{\rm mf}
&=&
g(\beta\sigma_++\beta^*\sigma_-),
\nonumber\\
\beta
&=&
-ig\langle\sigma_-\rangle
\left[
\frac{1}{\kappa/2+i\Delta_c}
-
\frac{1}{\kappa/2+W_0+i\Delta_c}
\right].
\label{eq:Hmf}
\end{eqnarray}
The subtraction avoids double counting the coherent
response already incorporated into the filtered
coefficients within this approximation.
The correction is particularly relevant for a narrow
reservoir resonance near the drive frequency.

We denote by LF+MF the linewidth-filtered Lindblad
description supplemented by $H_{\rm mf}$, with the mean
dipole and reference linewidths determined self-consistently
from its stationary state.
Once these quantities are fixed, LF+MF retains a
time-independent Lindblad generator.

The perturbative construction directly motivates the
flat-reservoir linewidths employed in $\LFz$ in the
resolved-triplet regime.
The self-consistent widths in LF incorporate a subset of
higher-order corrections. The expansion is taken at fixed
$\kappa>0$ and is not necessarily uniform as $\kappa\to0$,
particularly for a resonance at the drive frequency.
It provides a microscopic basis for the coefficients
but does not establish second-order accuracy of the full
completely positive generator or its two-time correlations
(Appendixes~\ref{app:perturbative} and \ref{app:poles}).

Table~\ref{tab:models} summarizes the theoretical descriptions.
The comparisons between BR and GA, between GA and LF, and
between LF and its two variants distinguish the effects of
complete positivity, linewidth filtering, self-consistency,
and the coherent mean-field correction. Comparison with PM
then establishes the accuracy of these approximations.

\begin{table}[t] 
\begin{ruledtabular}
\begin{tabular}{lp{0.48\columnwidth}c}
Model & Description & Equation(s) \\
\hline
OBE &
Spectrally flat background &
\eqref{eq:OBE} \\

BR &
Local sampling, Redfield generator &
\eqref{eq:Redfield} \\

GA &
Local sampling, geometric-arithmetic generator &
\eqref{eq:GA} \\

LF &
Linewidth filtering with self-consistent widths &
\eqref{eq:M2_master} \\

$\LFz$ &
Linewidth filtering with flat-reservoir widths &
\eqref{eq:M2_master} \\

LF+MF &
LF supplemented by a coherent mean-field correction &
\eqref{eq:M2_master}, \eqref{eq:Hmf} \\

PM &
Exact enlarged emitter--pseudomode description &
\eqref{eq:PM} \\
\end{tabular}
\end{ruledtabular}
\caption{ 
Summary of the theoretical descriptions employed in this
work. All emitter-only descriptions other than BR have
a time-independent Lindblad structure, with the
self-consistently determined coefficients held fixed.
Complete positivity is not guaranteed for BR.}
\label{tab:models}
\end{table}

\section{Fluorescence spectrum and diagnostics}
\label{sec:observables}

We characterize the resonance fluorescence through the
stationary incoherent dipole spectrum,
\begin{eqnarray}
S(\omega)
&=&
\frac{1}{\pi}\operatorname{Re}
\int_0^\infty d\tau\,
e^{-i(\omega-\omega_L)\tau}
G_{\rm conn}^{(1)}(\tau),
\label{eq:S}
\end{eqnarray}
where
\begin{eqnarray}
G_{\rm conn}^{(1)}(\tau)
&=&
\langle\delta\sigma_+(\tau)
\delta\sigma_-(0)\rangle_{\rm ss}
\label{eq:connected_correlation}
\end{eqnarray}
is the connected first-order dipole correlation function
in the rotating frame, with
$\delta\sigma_\pm=\sigma_\pm-\langle\sigma_\pm\rangle_{\rm ss}$
and $\langle\cdot\rangle_{\rm ss}$ denoting stationary
expectation values.
Subtracting the mean dipole removes the coherent elastic
contribution at $\omega_L$.
The normalization in Eq.~\eqref{eq:S} yields
\begin{eqnarray}
\int_{-\infty}^{\infty}d\omega\,S(\omega)
&=&
\langle\sigma_+\sigma_-\rangle_{\rm ss}
-
|\langle\sigma_-\rangle_{\rm ss}|^2,
\label{eq:spectral_weight}
\end{eqnarray}
which gives the total incoherent dipole spectral weight.

For each emitter-only model $X$, the connected correlation
function is evaluated using the QRT,
\begin{eqnarray}
G_{{\rm conn},X}^{(1)}(\tau)
&=&
\operatorname{Tr}_S
\left[
\sigma_+e^{\mathcal{L}_X\tau}
(\delta\sigma_-\rho_{X,{\rm ss}})
\right],
\label{eq:QRT}
\end{eqnarray}
where $\mathcal{L}_X$ is the corresponding dynamical
generator and $\rho_{X,{\rm ss}}$ its stationary state.
For PM, the same prescription is applied in the enlarged
emitter--pseudomode space using $\mathcal{L}_{\rm PM}$ and
$\varrho_{\rm ss}$.
While the regression prescription is exact for the enlarged
Markovian dynamics of PM, its application to the approximate
emitter-only descriptions need not reproduce the exact
stationary two-time correlations.

For a broadband radiative output channel associated with
the jump operator $\sqrt{\gamma_0}\sigma_-$, standard
input--output theory relates $\gamma_0 S(\omega)$ to the
incoherent photon-flux spectrum emitted into that channel,
after removal of any coherent input contribution.
This provides a common physical observable for comparing
the different descriptions.
The spectrum of radiation leaking through the structured
reservoir resonance, governed by pseudomode correlations,
is a distinct observable and is not considered here.

To quantify the accuracy of an emitter-only model $X$,
we introduce the relative spectral distance
\begin{eqnarray}
D_S(X,\PM)
&=&
\frac{
\displaystyle\int_{\mathcal I}d\omega\,
|S_X(\omega)-S_{\PM}(\omega)|
}{
\displaystyle\int_{\mathcal I}d\omega\,
S_{\PM}(\omega)
},
\label{eq:DS}
\end{eqnarray}
where $\mathcal I=\{\omega:|\omega-\omega_L|\leq200\gamma_0\}$.
This measure is sensitive to differences in both the
spectral shape and the integrated spectral weight.

To characterize the redistribution of spectral weight
between the Mollow sidebands, we define the integrated
sideband asymmetry
\begin{eqnarray}
A_W
&=&
\frac{P_+-P_-}{P_++P_-},
\nonumber\\
P_\pm
&=&
\int_{|\omega-\omega_L\mp\Omega_R|<\Omega_R/2}
d\omega\,S(\omega),
\label{eq:AW}
\end{eqnarray}
where $P_\pm$ are the spectral weights integrated over
nonoverlapping windows centered at the unperturbed upper
and lower sideband frequencies.
The windows follow the dressed-transition frequencies
as $\Omega_R$ is varied.
Negative and positive values of $A_W$ indicate a larger
integrated spectral weight in the lower and upper
sidebands, respectively.
The central spectral weight is defined analogously as
\begin{eqnarray}
P_0
&=&
\int_{|\omega-\omega_L|<\Omega_R/2}
d\omega\,S(\omega).
\label{eq:P0}
\end{eqnarray}
For spectrally resolved peaks, we also determine the
central-line FWHM $F_0$ and estimate the sideband linewidths
$F_\pm$ as twice the HWHM measured along their outer spectral
flanks. These quantities are extracted from the calculated
spectra and are distinct from the auxiliary reference widths
$2W_\alpha$ used for linewidth filtering. The outer-flank
prescription reduces the influence of overlap with the
central line without assuming a symmetric sideband profile.
For sweeps of the Rabi frequency, the width of a negative
asymmetry dip is defined by its two half-depth crossings,
measured relative to the zero-asymmetry reference $A_W=0$.

Details of the numerical implementation and convergence
analysis are provided in Appendix~\ref{app:numerics}.  

\section{Results}
\label{sec:results}

Unless otherwise specified, we consider resonant driving
($\Delta=0$) with $\Omega=5\gamma_0$ and a reservoir
resonance tuned to the unperturbed upper Mollow sideband
($\Delta_c=\Omega_R=5\gamma_0$).
Spectral errors are evaluated relative to PM using
Eq.~\eqref{eq:DS}, with numerical convergence to within
$10^{-4}$ in $D_S$ (Appendix~\ref{app:numerics}).

\subsection{Spectral accuracy at fixed peak spectral density}
\label{sec:scan}

\begin{figure*}[t]
\centering
\includegraphics[width=0.88\textwidth]{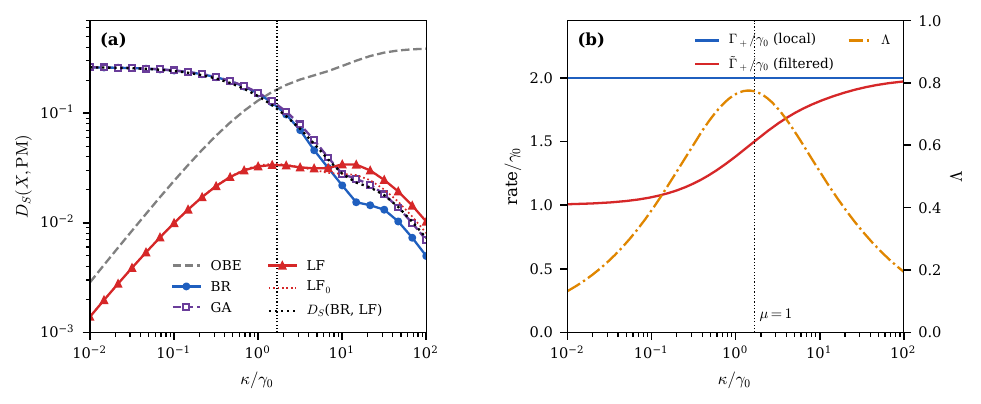}
\caption{
Spectral accuracy along the fixed-peak parameter path
$4g^2/\kappa=\gamma_0$, for $\Delta=0$ and
$\Omega=\Delta_c=5\gamma_0$.
(a) Spectral errors relative to PM and the spectral
distance between BR and LF (dotted curve).
(b) Locally sampled and filtered upper-sideband
dissipative coefficients (left axis) and the
coupling-to-loss parameter $\Lambda$ (right axis).
The vertical dotted line marks $\mu=1$.
}
\label{fig:scan}
\end{figure*}

We first investigate the spectral accuracy of the reduced
descriptions as the reservoir resonance is narrowed along
the parameter path
\begin{eqnarray}
\frac{4g^2}{\kappa}=\gamma_0,
\qquad
g=\frac{\sqrt{\kappa\gamma_0}}{2}.
\label{eq:fixed_peak_path}
\end{eqnarray}
Along this path, the locally sampled upper-sideband
coefficient remains fixed at $\Gamma_+=2\gamma_0$,
whereas the integrated spectral weight $g^2$ of the
resonance decreases in proportion to $\kappa$.
As $\kappa$ decreases from $100\gamma_0$ to
$0.01\gamma_0$, the spectral-resolution parameter $\mu$
increases from $0.03$ to $150$, crossing unity at
$\kappa\simeq1.67\gamma_0$, while $\Lambda$ does not
exceed $0.78$ [Fig.~\ref{fig:scan}(b)].
This parameter path therefore enhances intra-line
frequency selectivity without entering the regime
of strong coherent coupling relative to dissipation.

\begin{figure*}[t]
\centering
\includegraphics[width=445pt]{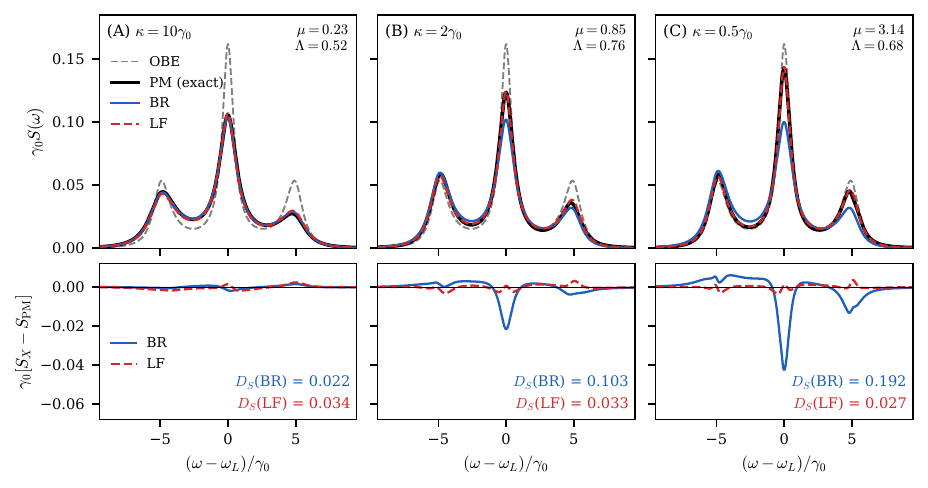}
\caption{
Incoherent emitter dipole spectra (upper panels) and
their deviations from PM (lower panels) at points A, B,
and C [Eq.~\eqref{eq:pointsABC}] along the parameter
path $4g^2/\kappa=\gamma_0$, for $\Delta=0$ and
$\Omega=\Delta_c=5\gamma_0$.
The GA spectra closely follow those of BR and are not
shown separately.
}
\label{fig:spectra}
\end{figure*}

We consider three representative parameter points,
\begin{eqnarray}
(\kappa_{\rm A},\kappa_{\rm B},\kappa_{\rm C})
=
\gamma_0(10,2,0.5),
\label{eq:pointsABC}
\end{eqnarray}
with the corresponding coupling strengths determined by
Eq.~\eqref{eq:fixed_peak_path}.
These points span the regimes in which the upper-sideband
linewidth is smaller than, comparable to, and larger
than the reservoir resonance linewidth.
The corresponding spectra and quantitative errors are
presented in Fig.~\ref{fig:spectra} and
Table~\ref{tab:scan}, respectively.

\begin{table*}[t]
\begin{ruledtabular}
\begin{tabular}{ccccc|ccccc|ccc}
\multicolumn{5}{c|}{Characteristic parameters}
&
\multicolumn{5}{c|}{$D_S$ (\%), $\Omega=5\gamma_0$}
&
\multicolumn{3}{c}{$D_S$ (\%), $\Omega=10\gamma_0$}
\\
Point &
$\kappa/\gamma_0$ &
$\mu$ &
$\Lambda$ &
$\tilde{\Gamma}_+/\gamma_0$ &
OBE & BR & GA & LF & $\LFz$ &
OBE & BR & LF \\
\hline
A & 10  & 0.23 & 0.52 & 1.82 &
26.9 & 2.2  & 2.8  & 3.4 & 2.8 &
25.9 & 3.3  & 2.6 \\

B & 2   & 0.85 & 0.76 & 1.54 &
17.6 & 10.3 & 10.8 & 3.3 & 3.4 &
18.2 & 12.4 & 4.1 \\

C & 0.5 & 3.14 & 0.68 & 1.24 &
8.6  & 19.2 & 19.4 & 2.7 & 2.7 &
8.6  & 21.0 & 3.0 \\
\end{tabular}
\end{ruledtabular}
\caption{
Characteristic parameters and relative spectral errors
$D_S(X,\PM)$ at representative points along the path
$4g^2/\kappa=\gamma_0$, with resonant driving and
$\Delta_c=\Omega$.
The quantities $\mu$, $\Lambda$, and
$\tilde{\Gamma}_+/\gamma_0$ correspond to
$\Omega=5\gamma_0$.
The locally sampled coefficient remains fixed at
$\Gamma_+=2\gamma_0$ throughout.
The last three columns show the corresponding spectral
errors for $\Omega=\Delta_c=10\gamma_0$.
}
\label{tab:scan}
\end{table*}
At point A, both BR and LF reproduce PM within a few percent,
although the resonance produces a substantial deviation
from the OBE. As the resonance is narrowed, the BR error
grows markedly and at C exceeds twice the error of neglecting
the resonance, whereas the LF error remains below $3\%$.
An overestimated $\Gamma_+$ alters both dressed-state
populations and coherence decay rates, affecting all three
lines rather than only the resonant sideband.
The comparison at $\Omega=10\gamma_0$ confirms the improvement
for a better-resolved triplet, and the comparable errors of
LF and $\LFz$ indicate that self-consistency is a minor
correction along this path. 

Figure~\ref{fig:scan}(a) shows the spectral errors as
$\kappa$ varies from $100\gamma_0$ to $0.01\gamma_0$.
The BR error increases monotonically from $0.5\%$ to
$26.2\%$, even though $\Lambda$ decreases in the
narrow-resonance regime. The PM spectrum approaches the
background OBE result, whereas BR retains the resonant
enhancement $\Gamma_+-\gamma_0=\gamma_0$.
LF accounts for the diminishing overlap through
Eq.~\eqref{eq:reduction}.

The LF error never exceeds $3.4\%$ and decreases to
$1.0\%$ at $\kappa=0.1\gamma_0$. For
$\kappa\leq\gamma_0$, it is at least a factor of $2.1$
smaller than that of the OBE, demonstrating that the
improvement is not merely a consequence of the diminishing
influence of the resonance.
The spectral discrepancy of BR can therefore be substantially
reduced without retaining a dynamical reservoir degree of
freedom.

The BR and LF errors cross at $\kappa\simeq6.8\gamma_0$
($\mu\simeq0.30$); for broader resonances local sampling is
more accurate (Appendix~\ref{app:poles}).
The distance $D_S(\BR,\LF)$, evaluated with LF as the
reference, differs from $D_S(\BR,\PM)$ by less than $0.9$
percentage points for $\kappa\leq3.2\gamma_0$.
It provides a practical diagnostic of local-sampling error
where LF is reliable, rather than a model-independent bound. 

\subsection{Population redistribution and spectral line weights}
\label{sec:rate}

To identify the spectral improvements associated with linewidth
filtering, we examine the individual fluorescence lines and
the stationary dressed-state populations.
Table~\ref{tab:lines} compares the spectral weights, linewidths,
and upper-sideband peak positions at the representative
parameter points A, B, and C.

\begin{table}[!t]
\begin{ruledtabular}
\setlength{\tabcolsep}{1.6pt}
\begin{tabular}{llccccccc}
Point & Model & $P_0$ & $P_+$ & $P_-$ &
$F_0$ & $F_+$ & $\delta_+$ & $D_S$ split \\
\hline
A & PM & 0.240 & 0.082 & 0.129 & 1.72 & 2.16 & $-0.28$ & -- \\
  & BR & 0.239 & 0.085 & 0.127 & 1.74 & 2.11 & $-0.26$ & $0.8+1.4$ \\
  & LF & 0.237 & 0.086 & 0.123 & 1.65 & 2.07 & $-0.24$ & $1.0+2.4$ \\
B & PM & 0.239 & 0.087 & 0.135 & 1.42 & 1.74 & $-0.22$ & -- \\
  & BR & 0.223 & 0.080 & 0.144 & 1.63 & 1.62 & $-0.20$ & $5.6+4.7$ \\
  & LF & 0.237 & 0.091 & 0.133 & 1.36 & 1.55 & $-0.15$ & $1.1+2.2$ \\
C & PM & 0.245 & 0.100 & 0.124 & 1.22 & 1.64 & $-0.20$ & -- \\
  & BR & 0.219 & 0.079 & 0.145 & 1.63 & 1.59 & $-0.21$ & $9.3+10.0$ \\
  & LF & 0.245 & 0.101 & 0.123 & 1.18 & 1.44 & $-0.12$ & $1.1+1.6$ \\
\end{tabular}
\end{ruledtabular}
\caption{
Line-resolved spectral quantities at points A, B, and C for
$\Omega=\Delta_c=5\gamma_0$.
Here, $P_0$ and $P_\pm$ denote the integrated spectral weights,
$F_0$ is the central-line FWHM, $F_+$ is the outer-flank
linewidth estimate of the upper sideband, and
$\delta_+=\omega_+^{\rm peak}-(\omega_L+\Omega_R)$ is its
peak displacement from the unperturbed transition frequency.
Linewidths and frequency shifts are expressed in units of
$\gamma_0$.
The last column separates the contributions to $D_S$ from
the central region, $|\omega-\omega_L|<\Omega_R/2$, and
the remaining spectral interval, in percentage points.
For the OBE, $P_0=0.249$, $P_\pm=0.112$, $F_0=1.04$,
$F_+=1.39$, and $\delta_+=-0.11$.
}
\label{tab:lines}
\end{table}
 
At B and C, the BR error is distributed nearly equally
between the central region and the rest of the spectrum.
Excessive transfer from $|+\rangle$ to $|-\rangle$ due
to the overestimated $\Gamma_+$ redistributes spectral
weight toward the lower sideband and broadens the central
line excessively.
LF reproduces the three integrated weights and the central
linewidth to within approximately $5\%$ at these points.
However, it underestimates the upper-sideband linewidth by
$11$--$12\%$ and captures less than half of the additional
peak displacement relative to the OBE. Thus, correcting
the population transfer rates does not necessarily reproduce
all details of the correlation dynamics.

A more direct assessment of the filtered coefficients is
provided by the stationary dressed-state populations
$p_\pm=\langle\pm|\rho_{\rm ss}|\pm\rangle$.
For resonant driving, the secular population-transfer rates
associated with $A_+$ and $A_-$ are $\Gamma_+/4$ and
$\Gamma_-/4$, respectively, yielding the stationary balance
\begin{eqnarray}
\Gamma_+p_+&=&\Gamma_-p_-.
\label{eq:population_balance}
\end{eqnarray}
Using this relation to infer an effective upper-sideband
coefficient from the stationary populations, we define
the dimensionless enhancement
\begin{eqnarray}
\eta
&\equiv&
\frac{\Gamma_-p_-/p_+-\gamma_0}{4g^2/\kappa},
\label{eq:eta}
\end{eqnarray}
where $\Gamma_-$ is the locally sampled lower-sideband
coefficient.
This quantity can be evaluated for all models, including PM,
using the reduced emitter state.
Within the secular description, local sampling predicts
$\eta=1$, whereas linewidth filtering yields approximately
$\eta=(1+\mu)^{-1}$ when the modification of the off-resonant
lower-sideband coefficient is negligible.
Since Eq.~\eqref{eq:eta} relies on the secular population
balance, $\eta$ should be interpreted as a population-based
estimate of the effective rate rather than as an
independently determined decay coefficient.

\begin{figure}[!t]
\centering
\includegraphics[width=\columnwidth]{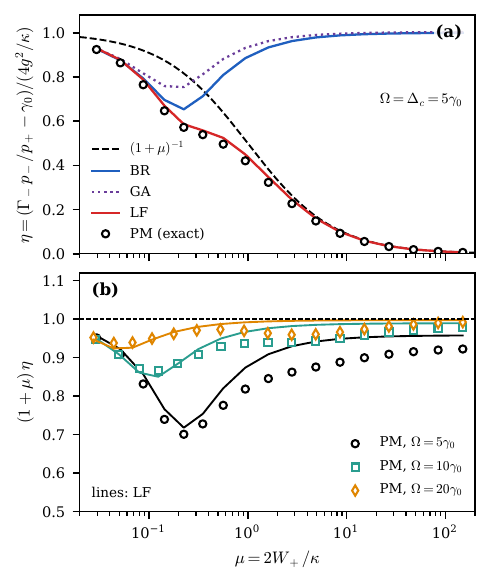}
\caption{
(a) Population-based enhancement $\eta$,
defined in Eq.~\eqref{eq:eta}, along the fixed-peak path
$4g^2/\kappa=\gamma_0$, for $\Delta=0$ and
$\Omega=\Delta_c=5\gamma_0$.
The dashed curve represents the linewidth-filtering
prediction $(1+\mu)^{-1}$.
(b) Ratio of $\eta$ to the linewidth-filtering prediction
for PM (symbols) and LF (lines), with
$\Omega=\Delta_c=5$, $10$, and $20\gamma_0$.
}
\label{fig:rate}
\end{figure}

Figure~\ref{fig:rate} demonstrates that the suppressed
resonant coefficient is consistent with the PM population
balance (see also Table~\ref{tab:eta} in
Appendix~\ref{app:numerics}).
At B and C, LF reproduces the PM values of $\eta$ to
within $8\%$, whereas BR remains close to the local-sampling
prediction. For $\mu\geq1$, the ratio
$(1+\mu)\eta_{\rm PM}$ increases from $0.85$--$0.92$
at $\Omega=5\gamma_0$ to $0.96$--$0.99$ at
$\Omega=20\gamma_0$, consistent with the increasing
validity of the secular population balance.
Replacing $2W_+$ by the PM linewidth estimate $F_+$
leaves this interpretation essentially unchanged.
For broad resonances ($\mu\lesssim0.3$), nonsecular
and dispersive contributions limit the interpretation of
$\eta$ as a single effective rate.
These results identify population redistribution as the
principal spectral improvement, with residual differences
in the detailed line profiles.

\subsection{Influence of dissipative coefficients and generator structure}
\label{sec:CP}

To identify the origin of the improvement obtained with LF,
we examine separately the effects of complete positivity,
linewidth filtering of the dissipative and dispersive
coefficients, the structure of the generator, and the
self-consistent determination of the reference linewidths.
The results are summarized in Table~\ref{tab:ablation}.

\begin{table}[!t] 
\begin{ruledtabular}
\setlength{\tabcolsep}{3pt}
\begin{tabular}{p{0.44\columnwidth}p{0.50\columnwidth}}
Modification (reference) & Effect on $D_S$ \\
\hline
GA (BR)
& $\leq0.3$ ($\kappa\leq\gamma_0$);
  $\leq1.1$ (entire path) \\
LF (GA)
& $24.6\%\to1.0\%$
  ($\kappa=0.1\gamma_0$) \\
Filtered rates, local shifts (LF)
& $\leq0.01$ (A, B, C) \\
Filtered shifts, local rates (GA)
& $\leq0.01$ (B, C); $0.15$ (A) \\
$\LFz$ (LF)
& $\leq0.7$ (path);
  $\leq0.01$ ($\mathcal R$) \\
$\LFz$ (LF), $4g^2/\kappa=3\gamma_0$
& $+0.7$ to $+1.6$
  ($0.56\leq\kappa/\gamma_0\leq3.2$) \\
\end{tabular}
\end{ruledtabular}
\caption{ 
Influence of complete positivity, linewidth-filtered
coefficients, and self-consistent widths on the spectral
error $D_S$. Changes are in percentage points unless
explicit absolute errors are given; unsigned bounds denote
absolute changes. The path is defined in
Eq.~\eqref{eq:fixed_peak_path}, and $\mathcal R$ denotes
the 41 grid points in Fig.~\ref{fig:maps} satisfying
$\mu>1$ and $\Lambda<0.6$.
Additional generator comparisons are given in
Table~\ref{tab:generator_details}.}
\label{tab:ablation}
\end{table}

BR and GA yield nearly identical spectral errors along
the fixed-peak path [Fig.~\ref{fig:scan}(a)].
Replacing the locally sampled coefficients by their
filtered counterparts within the same Lindblad structure
substantially improves the spectrum for narrow resonances.
To separate the dissipative and dispersive contributions,
the corresponding local or filtered values are used
consistently in the jump operator and the full Hamiltonian
of Eq.~\eqref{eq:HLS}. The resulting comparisons
(Table~\ref{tab:ablation}) show that the improvement
originates predominantly from the dissipative coefficients,
with filtering of the dispersive coefficients having a
negligible effect at A, B, and C.

Alternative generator structures yield similar results:
using the filtered Redfield form changes the error by less
than one percentage point for $\Omega_R\geq5\gamma_0$
in the investigated scans with $\kappa\leq\gamma_0$, and applying the
geometric-arithmetic construction only to the structured
contribution produces similarly small changes
(Table~\ref{tab:generator_details}).
The self-consistent reference linewidths provide only a
minor correction in the regime $\mu>1$, $\Lambda<0.6$.
They become more relevant for larger peak spectral
densities, improving the accuracy by up to $1.6$
percentage points for $4g^2/\kappa=3\gamma_0$, but can
slightly increase the error for broad resonances.

Although BR is not generally completely positive, its
observed violations of state positivity and spectral
nonnegativity along the fixed-peak path are small.
For the initial state $|g\rangle$, the minimum eigenvalue
of the reduced state is between $-1.0\times10^{-3}$ and
$-0.7\times10^{-3}$ for $\kappa\leq3.2\gamma_0$.
Negative spectral values have magnitudes below $10^{-4}$ of
the maximum. These tests do not imply positivity for
arbitrary initial states.
Secularization, by contrast, introduces appreciable
spectral deviations even at $g=0$
(Table~\ref{tab:generator_details}).
We therefore retain nonsecular generators and use secular
dynamics only for the reference linewidths. 

\subsection{Regimes of spectral accuracy}
\label{sec:maps}

\begin{figure*}[!t]
\centering
\includegraphics[width=0.86\textwidth]{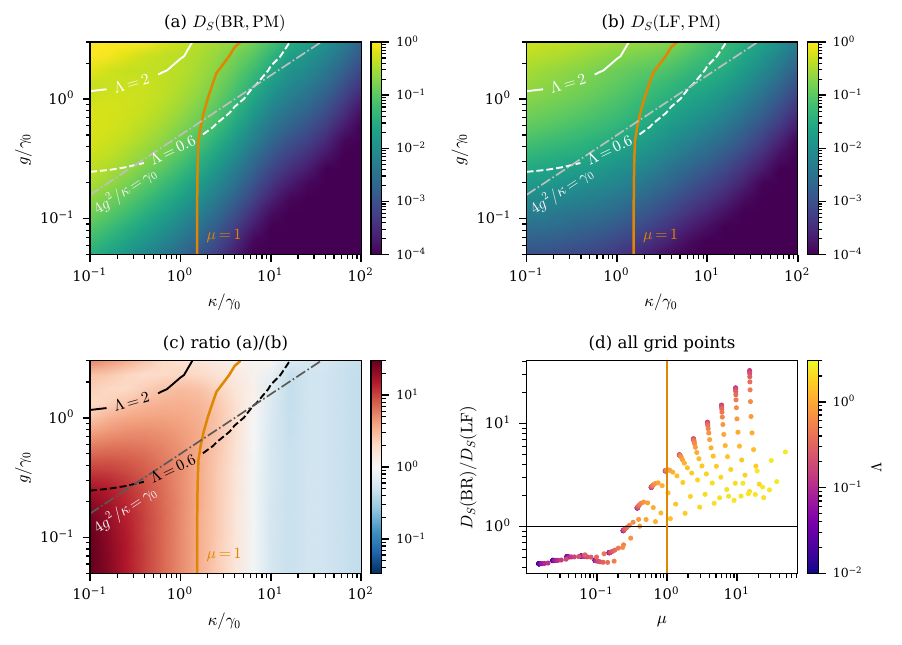}
\caption{
Spectral accuracy in the $(g,\kappa)$ plane for $\Delta=0$
and $\Omega=\Delta_c=5\gamma_0$.
(a) Redfield error, (b) linewidth-filtered error, and
(c) ratio of the two errors, with red indicating higher
accuracy of LF.
The contours correspond to $\mu=1$ (orange),
$\Lambda=0.6$ (dashed), and $\Lambda=2$ (solid).
The dash-dotted curve denotes the fixed-peak path
$4g^2/\kappa=\gamma_0$ considered in Fig.~\ref{fig:scan}.
(d) Error ratio as a function of $\mu$ for all 256 grid
points, with the color indicating $\Lambda$.
}
\label{fig:maps}
\end{figure*}

We now examine the spectral accuracy of the reduced
descriptions over a broader parameter range, using the
spectral-resolution parameter $\mu$ and the coupling-to-loss
parameter $\Lambda$ to characterize the relative importance
of finite-linewidth effects and coherent emitter--resonance
coupling, respectively.
Figure~\ref{fig:maps} shows the spectral errors on a
$16\times16$ logarithmic grid spanning
$0.05\leq g/\gamma_0\leq3$ and
$0.1\leq\kappa/\gamma_0\leq100$.
At each grid point, $\mu$ and $\Lambda$ are evaluated using
the self-consistent reference linewidths of LF.
Three representative parameter regimes are summarized in
Table~\ref{tab:accuracy_regimes}.

\begin{table*}[!t]
\begin{ruledtabular}
\begin{tabular}{lclccc}
 & & & \multicolumn{3}{c}{Median (maximum) spectral error (\%)} \\
Parameter regime & Points & Dominant physical consideration
& OBE & BR & LF \\
\hline
$\mu\leq0.3$, $\Lambda\leq0.6$
& 105 & Weak intra-line frequency selectivity
& 0.80 (44) & 0.04 (2.6) & 0.06 (4.0) \\

$\mu>1$, $\Lambda<0.6$
& 41 & Finite-linewidth effects
& 1.05 (6.6) & 3.6 (32) & 0.36 (2.0) \\

$\Lambda\geq2$
& 20 & Coherent emitter--resonance coupling
& 68 (84) & 51 (270) & 28 (51) \\
\end{tabular}
\end{ruledtabular}
\caption{
Spectral errors in three representative parameter regimes
of Fig.~\ref{fig:maps}.
The parameters $\mu$ and $\Lambda$ are evaluated from
the self-consistent linewidths of LF.
The regime boundaries are empirical and characterize
the investigated parameter grid rather than universal
thresholds.
}
\label{tab:accuracy_regimes}
\end{table*}

For $\mu\leq0.3$ and $\Lambda\leq0.6$, the reservoir
spectral density varies weakly across the fluorescence
linewidth.
Both BR and LF yield small median spectral errors, with
local sampling providing slightly higher accuracy.
Linewidth filtering becomes particularly effective in the
regime $\mu>1$ and $\Lambda<0.6$, where the upper-sideband
linewidth exceeds that of the reservoir resonance, while
coherent emitter--resonance coupling remains weak relative
to dissipation.
In this regime, the LF error does not exceed $2.0\%$,
whereas the BR and OBE errors reach $32\%$ and $6.6\%$,
respectively.
Across all 41 grid points in this regime, LF reduces
the spectral error relative to BR by factors of
$4.9$--$33$ and relative to the OBE by factors of
$2.4$--$3.8$.

For the sampled points satisfying $\Lambda\geq2$, coherent
emitter--resonance coupling becomes increasingly important
and all three reduced descriptions tested here exhibit
substantial spectral errors. 
Although linewidth filtering improves the median accuracy
relative to BR, it cannot adequately account for the
coherent dynamics of the resonance.
Appreciable violations of positivity also occur in regions
of larger $\Lambda$: negative spectral values with
magnitudes exceeding $10^{-3}$ of the spectral maximum
are observed only for $\Lambda\geq0.78$, while violations
of state positivity exceeding $10^{-2}$ occur only for
$\Lambda\geq0.81$ within the investigated grid.

The relative accuracy of BR and LF is organized primarily
by $\mu$ [Fig.~\ref{fig:maps}(d)].
For fixed $g$, the crossover between the two descriptions
occurs at $\mu\simeq0.26$--$0.42$, with the larger values
associated with stronger emitter--resonance coupling
($g\gtrsim1.3\gamma_0$).
For $\mu>1$, LF is more accurate than BR at all 107 grid
points.
The improvement reaches a factor of $33$ for
$\Lambda<0.6$, but does not exceed a factor of $8$
for $\Lambda\geq1$.
 
Thus, $\mu$ organizes the importance of linewidth filtering,
whereas $\Lambda$ characterizes the increasing relevance of
coherent resonance dynamics. Their empirical boundaries
summarize the accuracy of the tested reduced descriptions
rather than imposing a universal criterion on emitter-only
master equations. 

\subsection{Dependence on driving, resonance tuning, and dephasing}
\label{sec:robust}

\begin{figure*}[!t]
\centering
\includegraphics[width=443pt]{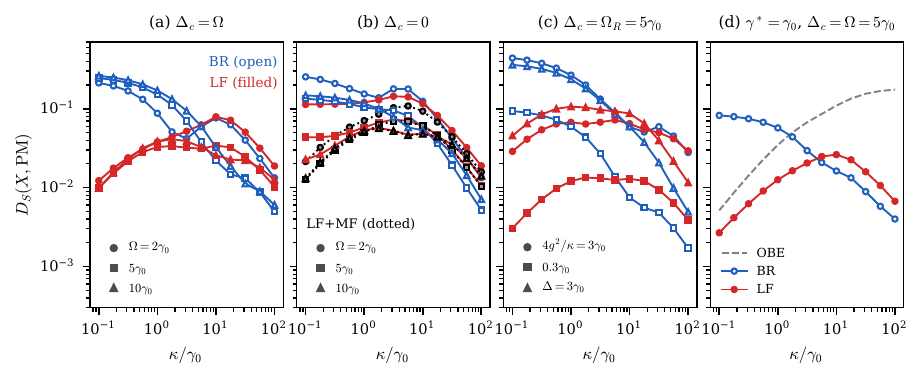}
\caption{
Spectral errors of BR (blue, open symbols) and LF
(red, filled symbols) for different driving and reservoir
parameters.
(a) Resonance tuned to the upper sideband
($\Delta_c=\Omega$).
(b) Resonance tuned to the drive frequency ($\Delta_c=0$),
including the LF+MF description with the self-consistent
mean-field correction of Eq.~\eqref{eq:Hmf}
(dotted curves with gray symbols).
In (a) and (b), $\Delta=0$ and $4g^2/\kappa=\gamma_0$.
(c) Peak spectral-density scales $4g^2/\kappa=3\gamma_0$
and $0.3\gamma_0$ for $\Omega=5\gamma_0$, and detuned
driving with $\Delta=3\gamma_0$, $\Omega=4\gamma_0$,
and $4g^2/\kappa=\gamma_0$.
In all three cases, $\Delta_c=\Omega_R=5\gamma_0$.
(d) Additional Markovian pure dephasing at the rate
$\gamma^*=\gamma_0$, for $\Delta=0$,
$\Omega=\Delta_c=5\gamma_0$, and
$4g^2/\kappa=\gamma_0$.
The OBE error is shown for comparison.
}
\label{fig:robust}
\end{figure*}

We further examine linewidth filtering by varying the
driving strength, emitter--drive detuning, reservoir
resonance frequency, and peak spectral density over
$0.1\leq\kappa/\gamma_0\leq100$.
Representative scans and narrow-resonance errors are shown
in Fig.~\ref{fig:robust} and Table~\ref{tab:robust}.

\begin{table}[!t]
\begin{ruledtabular}
\setlength{\tabcolsep}{2.4pt}
\begin{tabular}{cccccccc}
$\Omega$ & $\Delta$ & $\Delta_c$ & $4g^2/\kappa$
& OBE & BR & LF & LF+MF \\
\hline
\multicolumn{8}{l}{\emph{Resonance at the upper sideband}} \\
2  & 0    & 2  & 1   & 2.9  & 21.2 & 1.2  & 1.2 \\
5  & 0    & 5  & 1   & 2.4  & 24.5 & 1.0  & 1.0 \\
10 & 0    & 10 & 1   & 2.4  & 26.1 & 1.0  & 1.0 \\
5  & 0    & 5  & 3   & 7.0  & 43.9 & 2.9  & 2.9 \\
5  & 0    & 5  & 0.3 & 0.73 & 9.4  & 0.31 & 0.31 \\
4  & 3    & 5  & 1   & 4.7  & 36.0 & 4.5  & 4.5 \\
4  & $-3$ & 5  & 1   & 4.2  & 51.4 & 2.4  & 2.4 \\
\multicolumn{8}{l}{\emph{Resonance at the drive frequency}} \\
2  & 0    & 0  & 1   & 12.1 & 25.4 & 11.3 & 2.1 \\
5  & 0    & 0  & 1   & 4.7  & 13.4 & 4.4  & 1.3 \\
10 & 0    & 0  & 1   & 2.4  & 14.8 & 2.3  & 1.3 \\
\multicolumn{8}{l}{\emph{Pure dephasing} $\gamma^*=\gamma_0$} \\
5  & 0    & 5  & 1   & 0.51 & 8.2  & 0.27 & -- \\
\multicolumn{8}{l}{\emph{Ion--cavity parameters} ($\kappa=0.36\gamma_0$)} \\
3  & 0    & 3  & 3.2 & 18.3 & 30.6 & 4.9  & -- \\
5  & 0    & 5  & 3.2 & 18.2 & 37.6 & 5.9  & -- \\
10 & 0    & 10 & 3.2 & 18.4 & 42.8 & 7.0  & -- \\
\end{tabular}
\end{ruledtabular}
\caption{
Spectral errors $D_S$ (\%) for different driving and
reservoir parameters at $\kappa=0.1\gamma_0$, unless
otherwise specified.
Frequencies and rates are expressed in units of $\gamma_0$.
The last block uses parameters representative of the
ion--cavity system of Ref.~\cite{Takahashi2020},
with $\kappa=0.36\gamma_0$ and $g=0.53\gamma_0$.
A dash indicates that the corresponding model was not
evaluated.
}
\label{tab:robust}
\end{table}

\emph{Driving strength and resonance tuning.---}
LF is more accurate than BR at all 78 sampled points with
$\kappa<2\gamma_0$. For a resonance tuned to the upper
sideband with resonant driving and $4g^2/\kappa=\gamma_0$,
the LF errors are close to $1\%$ at $\kappa=0.1\gamma_0$,
in contrast to BR errors exceeding $20\%$.
The improvement also persists for stronger reservoir
coupling and detuned driving.
At broader resonances ($\kappa\geq3\gamma_0$), the
ranking depends on the parameters; wherever BR is more
accurate, the difference does not exceed $2.8$ percentage
points. The crossover occurs near $\mu=0.9$, $0.3$, and
$0.15$ for $\Omega/\gamma_0=2$, $5$, and $10$, respectively.
At the weaker drive, the neighboring fluorescence lines
overlap more strongly, and the resolved-triplet approximation
is less accurate.
For intermediate resonance tunings, where a very narrow
resonance lies between adjacent transitions, both descriptions
yield errors below $3\%$ at $\kappa=0.1\gamma_0$.

\emph{Resonance at the drive frequency.---}
The stationary mean dipole acts as a monochromatic source
at the drive frequency. The PM equation gives
\begin{eqnarray}
\langle b\rangle_{\rm ss}
&=&
-\frac{ig\langle\sigma_-\rangle_{\rm ss}}
{\kappa/2+i\Delta_c},
\label{eq:PM_meanfield}
\end{eqnarray}
which is satisfied by the numerical stationary states to
within $5\times10^{-9}$.
For $\Delta_c=0$, the coherent field acting on the emitter
is proportional to $g\langle b\rangle_{\rm ss}$ and can
remain finite as $\kappa\to0$ at fixed $4g^2/\kappa$.
Thus, unlike the fluctuating dipole contributions, this
response is not suppressed by the fluorescence linewidth.
It accounts for the residual errors of LF near the drive
frequency, particularly for weaker driving.

The mean-field correction of Eq.~\eqref{eq:Hmf} substantially
improves the spectrum [Fig.~\ref{fig:robust}(b)].
For $\Omega=2\gamma_0$ and $\kappa=0.1\gamma_0$, the
in-phase drive amplitude $\Omega+2g\operatorname{Re}\beta
=1.77\gamma_0$ is close to the value $1.74\gamma_0$
inferred from the PM field. The spectral error decreases
from $11.3\%$ to $2.1\%$ at this point, and from $12.0\%$
to $7.1\%$ at $\kappa=\gamma_0$. The improvement occurs
at all sampled linewidths in the three central-resonance
scans.
The subtraction in Eq.~\eqref{eq:Hmf} is important:
including the full coherent field rather than the correction
would give an error of $23\%$ at $\Omega=2\gamma_0$ and
$\kappa=100\gamma_0$, compared with $1.9\%$ for LF.
Away from the drive frequency the correction is small,
increasing the spectral error by at most $0.07$ percentage
points in the investigated cases.

\emph{Pure dephasing.---}
We introduce homogeneous broadening by adding
$(\gamma^*/2)\mathcal D[\sigma_z]$ to all generators,
where $\gamma^*$ is the decay rate of the bare emitter
coherence due to pure dephasing.
For resonant driving, the secular filtered reference widths
are modified to
\begin{eqnarray}
W_0
&=&
\tilde\Gamma_+c^4+\tilde\Gamma_-s^4+\gamma^*,
\nonumber\\
W_\pm
&=&
\frac{W_0}{2}+2\tilde\Gamma_0s^2c^2,
\label{eq:W_dephasing}
\end{eqnarray}
with $c=s=1/\sqrt{2}$. At $g=0$ these reduce to
\begin{eqnarray}
W_0^{(0)}
&=&
\frac{\gamma_0}{2}+\gamma^*,
\nonumber\\
W_\pm^{(0)}
&=&
\frac{3\gamma_0}{4}+\frac{\gamma^*}{2}.
\label{eq:dephasing_widths}
\end{eqnarray}
The increased widths modify the spectral overlap, as in
linewidth-dependent excitation transfer in cavity QED
\cite{Auffeves2009,Grange2015}.
For $\gamma^*=\gamma_0$, LF remains more accurate for
narrow resonances [Fig.~\ref{fig:robust}(d)].
However, the crossover shifts from $\kappa\simeq6.8\gamma_0$
($\mu\simeq0.30$) to $4.6\gamma_0$ ($\mu\simeq0.64$).
Hence broadening alone does not determine the relative accuracy:
the modified relaxation dynamics also plays a role.

\emph{Experimentally relevant parameters.---}
The trapped-ion fiber-cavity parameters of
Ref.~\cite{Takahashi2020},
$(g,\kappa_{\rm HWHM},\gamma_{\rm HWHM})
=2\pi\times(12.3,4.1,11.5)\,{\rm MHz}$,
correspond to $\kappa\simeq0.36\gamma_0$,
$g\simeq0.53\gamma_0$, and
$4g^2/\kappa\simeq3.2\gamma_0$ in our conventions.
For $\Omega=\Delta_c=5\gamma_0$, one obtains
$\mu=4.7$ and $\Lambda=1.06$. Despite the nonnegligible
coherent coupling, LF reduces the BR error by approximately
a factor of six for all three driving strengths considered
(Table~\ref{tab:robust}). The two-level approximation
illustrates an accessible parameter regime; quantitative
predictions for the ion require its multilevel structure.
In broader cavity implementations, local sampling is
expected to be adequate if the cavity linewidth exceeds
the fluorescence linewidth and weak-coupling conditions hold.

\subsection{Reservoir-induced sideband asymmetry}
\label{sec:asymmetry}

The redistribution of spectral weight between the Mollow
sidebands provides an experimentally accessible means of
distinguishing local sampling from linewidth filtering.
For resonant driving in the resolved-triplet regime, the
integrated upper- and lower-sideband weights are approximately
proportional to the stationary dressed-state populations
$p_+$ and $p_-$, respectively.
Using the secular population balance in
Eq.~\eqref{eq:population_balance}, the sideband asymmetry
defined in Eq.~\eqref{eq:AW} becomes
\begin{eqnarray}
A_W
&\simeq&
\frac{\Gamma_--\Gamma_+}{\Gamma_-+\Gamma_+}.
\label{eq:AWsec}
\end{eqnarray}
An enhancement of $\Gamma_+$ relative to $\Gamma_-$
increases population transfer from $|+\rangle$ to
$|-\rangle$, thereby reducing the spectral weight of the
upper sideband \cite{Zhu1988}.
The sideband asymmetry thus provides a sensitive probe
of the reservoir-induced population-transfer rates.

\begin{figure*}[!t]
\centering
\includegraphics[width=445pt]{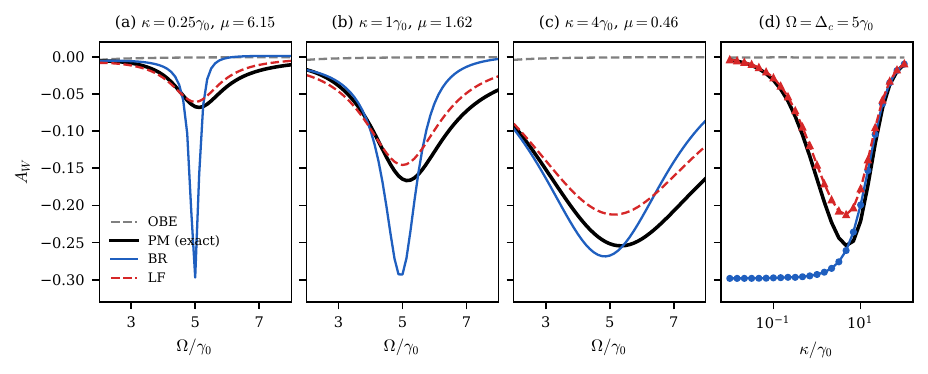}
\caption{
Sideband asymmetry $A_W$ for resonant driving ($\Delta=0$),
with $\Delta_c=5\gamma_0$ and $4g^2/\kappa=\gamma_0$.
(a)--(c) Dependence on the Rabi frequency $\Omega$, which
tunes the upper Mollow sideband through the reservoir
resonance, for $\kappa/\gamma_0=0.25$, $1$, and $4$,
respectively.
The integration windows $I_\pm$ follow the unperturbed
sideband frequencies, and the indicated values of $\mu$
are evaluated at $\Omega=5\gamma_0$.
(d) Dependence on the resonance linewidth $\kappa$ at
fixed $\Omega=5\gamma_0$.
}
\label{fig:asym}
\end{figure*}
\begin{table}[!t]
\begin{ruledtabular}
\begin{tabular}{lccc}
$\kappa/\gamma_0$ & 0.25 & 1 & 4 \\
$\mu$ & 6.2 & 1.6 & 0.46 \\
\hline
\multicolumn{4}{l}{\emph{Width of the asymmetry dip}} \\
BR & 0.33 & 1.26 & 4.51 \\
PM & 1.92 & 2.89 & -- \\
LF & 1.87 & 2.83 & -- \\
$(\kappa+2W_+)/\gamma_0$ & 1.79 & 2.62 & 5.85 \\
\hline
\multicolumn{4}{l}{\emph{Sideband asymmetry}} \\
BR at $\Omega=\Delta_c$ & $-0.297$ & $-0.293$ & $-0.268$ \\
PM, minimum & $-0.068$ & $-0.167$ & $-0.254$ \\
LF, minimum & $-0.061$ & $-0.146$ & $-0.212$ \\
\end{tabular}
\end{ruledtabular}
\caption{
Characteristics of the sideband asymmetry obtained by
varying the Rabi frequency $\Omega$,
[Figs.~\ref{fig:asym}(a)--\ref{fig:asym}(c)],
for $\Delta=0$, $\Delta_c=5\gamma_0$, and
$4g^2/\kappa=\gamma_0$.
The dip widths are measured between the two
half-depth crossings relative to $A_W=0$ and expressed
in units of $\gamma_0$. 
The parameters $\mu$ and $W_+$ are evaluated at
$\Omega=5\gamma_0$.
For $\kappa=4\gamma_0$, the PM and LF dip widths
cannot be determined within the scanned interval
$2\leq\Omega/\gamma_0\leq8$.
}
\label{tab:asym}
\end{table}

Figures~\ref{fig:asym}(a)--\ref{fig:asym}(c) show the
sideband asymmetry as the Rabi frequency is varied through
the resonance condition $\Omega=\Delta_c$.
A particularly clear distinction between local sampling
and linewidth filtering is provided by the width of the
resulting asymmetry dip.
In the Redfield description, the variation of $A_W$
is governed primarily by the reservoir linewidth $\kappa$.
By contrast, the PM results exhibit a substantially
broader variation, consistent with the effective overlap
linewidth $\kappa+2W_+$.
The width of the asymmetry dip need not coincide exactly
with either linewidth, since $A_W$ depends nonlinearly
on the transition rates [Eq.~\eqref{eq:AWsec}].

As shown in Table~\ref{tab:asym}, LF reproduces the PM
dip widths to within $3\%$ for $\kappa=0.25\gamma_0$
and $\kappa=\gamma_0$.
The distinction is particularly pronounced for the
narrowest resonance, for which the PM dip is approximately
six times broader than that predicted by BR.
A measurement of the sideband asymmetry as a function
of the Rabi frequency therefore provides a direct means
of assessing the finite-linewidth correction to the
reservoir coupling.

The depth of the asymmetry dip is likewise sensitive
to linewidth filtering.
Whereas the Redfield asymmetry at $\Omega=\Delta_c$
depends only weakly on $\kappa$, the magnitude of the
PM asymmetry decreases substantially as the resonance
is narrowed.
LF captures this behavior, although it remains less
accurate for the broadest resonance considered.
It also does not reproduce the small displacement of the
PM minimum to $\Omega\simeq5.1\gamma_0$ for
$\kappa\leq\gamma_0$, indicating residual differences
in the detailed fluorescence spectra.

The dependence on $\kappa$ along the fixed-peak path
is shown in Fig.~\ref{fig:asym}(d).
As $\kappa$ decreases, the Redfield asymmetry approaches
$-0.298$, close to the secular prediction
$A_W=-1/3$ obtained from Eq.~\eqref{eq:AWsec} with
$\Gamma_+=2\gamma_0$ and $\Gamma_-\simeq\gamma_0$.
The PM asymmetry, by contrast, exhibits a nonmonotonic
dependence on $\kappa$, attaining its largest magnitude
of $0.254$ near $\kappa=4.6\gamma_0$ before decreasing
toward zero in the narrow-resonance limit.
LF reproduces this qualitative behavior, yielding a
minimum of $-0.212$ near the same linewidth.
At $\kappa=0.01\gamma_0$, both PM and LF yield
$A_W\simeq-0.004$.

The suppression of the asymmetry for narrow resonances
is consistent with the reduction of the effective
upper-sideband coefficient by the factor $(1+\mu)^{-1}$
[Eq.~\eqref{eq:reduction}].
Consequently, an analysis based on local sampling may
substantially overestimate the influence of a narrow
reservoir resonance on the dressed-state populations. 
The principal features of the asymmetry are reproduced
by the time-homogeneous emitter-only model LF.
Reservoir-induced asymmetry thus does not, by itself,
establish that an explicit dynamical description of
reservoir memory is required.

\section{Discussion and conclusion}
\label{sec:discussion}
 
We have investigated finite-linewidth effects in the
resonance fluorescence of a driven two-level emitter coupled
to a single lossy resonance on a broadband radiative background.
A stationary-state perturbative construction that retains
broadband relaxation motivates the linewidth-filtered
coefficients of the three dressed-state channels and a
coherent mean-field correction near the drive frequency.
The resulting nonsecular Lindblad description accounts
for spectral overlap without explicitly retaining a
dynamical resonance degree of freedom.

The importance of linewidth filtering is particularly
evident along the fixed-peak spectral-density path:
narrowing the resonance prolongs reservoir correlations
while reducing its integrated spectral weight and coherent
coupling. For a resonance on the upper Mollow sideband,
local sampling retains a finite resonant enhancement,
whereas filtering accounts for the diminishing overlap.
In the sampled regime $\mu>1$, $\Lambda<0.6$, the maximum
spectral error of LF is $2.0\%$, compared with $32\%$
for BR and $6.6\%$ for the background OBE.
The improvement arises primarily from the filtered
dissipative coefficients, which accurately capture the
dressed-state population redistribution and associated
spectral weights. Local sampling remains appropriate for
sufficiently broad resonances and weak coupling; at
stronger coherent coupling, the tested emitter-only
descriptions become less reliable.

A spectroscopic test is provided by the Mollow sideband
asymmetry as the driving strength tunes a sideband through
the resonance. The PM asymmetry varies over a range
associated with the overlap linewidth $\kappa+2W_+$,
rather than the cavity linewidth alone, and its magnitude
ultimately decreases when the resonance is narrowed at
fixed peak spectral density. LF captures both trends.
These effects are relevant to trapped ions in fiber
cavities \cite{Takahashi2020}, superconducting emitters
in engineered environments
\cite{Astafiev2010,Harrington2019,LiuHouck2017},
and homogeneously broadened solid-state emitters.
Quantitative comparison with experiment requires accounting
for the detected radiation channel, spectral filtering,
and, where relevant, phonon-induced effects
\cite{RoyHughes2011,McCutcheon2016}.

The PM benchmark is exact within the adopted reservoir
model and the rotating-wave and wide-band approximations.
The perturbative justification concerns the stationary
state to second order in $g$ at fixed $\kappa$, within
the resolved-triplet approximation when identifying the
filtered coefficients. It does not establish the same
accuracy for the completely positive generator or its
two-time correlations; stationary spectral overlap and
dynamical pole shifts can involve different combinations
of the relaxation rates (Appendix~\ref{app:poles}).
The applicability to more general structured reservoirs
remains to be established.
Our principal conclusion is that substantial spectral
deviations from conventional Markovian theory can arise
from neglecting finite-linewidth effects.
Neither such deviations nor reservoir-induced sideband
asymmetry are, by themselves, sufficient evidence that
an explicit description of environmental memory is
required. Accurate reproduction of these spectral features
by an emitter-only Lindblad equation does not imply that
the underlying reduced dynamics lacks memory. A model-independent
criterion distinguishing the limitations of particular
approximations from those of the time-homogeneous Markovian
framework itself is a natural direction for future work.

\begin{acknowledgments}
S.D. acknowledges financial support from the University
Grants Commission (UGC), Government of India, through a
Senior Research Fellowship (SRF).
S.M. acknowledges financial support from the Council of
Scientific and Industrial Research (CSIR), Government of
India, through a Senior Research Fellowship (SRF).
\end{acknowledgments}

\section*{AI Use Disclosure}

The authors used ChatGPT (OpenAI) to assist with language
editing, \LaTeX{} formatting, numerical implementation,
preparation of figures, and refinement of the
scientific presentation. The authors directed the use of
the AI tool, reviewed and verified its output, and take
full responsibility for the scientific content, accuracy
of the calculations, interpretation of the results, and
conclusions of this work.

\appendix

\section{Perturbative construction of the stationary-state kernel}
\label{app:perturbative}

We derive the second-order stationary-state kernel
introduced in Sec.~\ref{sec:derivation} by treating
the coherent emitter--pseudomode interaction in
Eq.~\eqref{eq:HPM} perturbatively.
In the absence of emitter--pseudomode coupling, the
joint stationary state is
$\varrho^{(0)}=\rho_0\otimes|0_b\rangle\langle0_b|$,
where $\mathcal{L}_{\rm OBE}\rho_0=0$.

To first order in $g$, the emitter--pseudomode coherence
\begin{eqnarray}
X=\langle1_b|\varrho_{\rm ss}|0_b\rangle
\end{eqnarray}
satisfies
\begin{eqnarray}
0
&=&
\mathcal{L}_{\rm OBE}X
-\left(\frac{\kappa}{2}+i\Delta_c\right)X
-ig\sigma_-\rho_0.
\label{eq:perturbative_coherence}
\end{eqnarray}
Its solution is
\begin{eqnarray}
X
&=&
-ig\int_0^\infty d\tau\,
e^{-(\kappa/2+i\Delta_c)\tau}
\nonumber\\
&&\times
e^{\mathcal{L}_{\rm OBE}\tau}(\sigma_-\rho_0).
\label{eq:perturbative_X}
\end{eqnarray}
Tracing the joint stationary-state equation over the
pseudomode and retaining terms through second order
in $g$ gives
\begin{eqnarray}
\mathcal{L}_{\rm OBE}\rho^{(2)}
&=&
ig\left(
[\sigma_+,X]+[\sigma_-,X^\dagger]
\right).
\end{eqnarray}
Substituting Eq.~\eqref{eq:perturbative_X} yields the
stationary-state equation \eqref{eq:rho2} and the
kernel \eqref{eq:Kkernel}.

The propagated operator entering this kernel also
determines the stationary dipole correlation function
of the broadband-damped emitter,
\begin{eqnarray}
\langle\sigma_+(\tau)\sigma_-(0)\rangle_0
&=&
\operatorname{Tr}\left[
\sigma_+
e^{\mathcal{L}_{\rm OBE}\tau}
(\sigma_-\rho_0)
\right].
\label{eq:OBE_correlation}
\end{eqnarray}
Within the dressed-mode approximation of
Eq.~\eqref{eq:OBE_modes}, the kernel becomes
\begin{eqnarray}
\mathcal{K}\rho_0
&\simeq&
\sum_\alpha q_\alpha
[(A_\alpha-m_\alpha)\rho_0,\sigma_+]
\nonumber\\
&&+
\frac{g^2m}{\kappa/2+i\Delta_c}
[\rho_0,\sigma_+]
+\mathrm{H.c.},
\label{eq:Kdecomp}
\end{eqnarray}
where $q_\alpha$ is given by
Eq.~\eqref{eq:perturbative_coefficients}.

The stationary mean dipole induces a coherent
pseudomode amplitude
\begin{eqnarray}
\langle b\rangle_{\rm ss}
&=&
-\frac{igm}{\kappa/2+i\Delta_c}
+O(g^3).
\label{eq:meanfield}
\end{eqnarray}
Combining this contribution with the subtraction of
the means of the individual filtered channels gives
a time-independent generator
\begin{eqnarray}
\mathcal{L}\rho
&=&
\mathcal{L}_{\rm OBE}\rho
-i[H_{\rm mf},\rho]
\nonumber\\
&&+
\sum_\alpha
\left(
q_\alpha[A_\alpha\rho,\sigma_+]
+
q_\alpha^*[\sigma_-,\rho A_\alpha^\dagger]
\right),
\label{eq:Lderived}
\end{eqnarray}
where $H_{\rm mf}=g(\beta\sigma_++\beta^*\sigma_-)$
and, within the same dressed-mode approximation,
\begin{eqnarray}
\beta
&=&
-ig\left[
\frac{m}{\kappa/2+i\Delta_c}
\right.
\nonumber\\
&&\left.
-
\sum_\alpha
\frac{m_\alpha}
{\kappa/2+W_\alpha^{(0)}
+i(\Delta_c-\nu_\alpha)}
\right].
\label{eq:Hmf_general}
\end{eqnarray}
With the full mean-field expression
\eqref{eq:Hmf_general} and the background reference widths,
this generator reproduces the second-order stationary-state
correction within the dressed-mode approximation of
Eq.~\eqref{eq:OBE_modes}. This statement concerns the
stationary state, not the full time-dependent reduced dynamics. 
Approximating the second term in the brackets by
$m/(\kappa/2+W_0^{(0)}+i\Delta_c)$ gives the
simplified mean-field correction in Eq.~\eqref{eq:Hmf},
which is subsequently supplemented by self-consistency
in the LF+MF description.

Finally, we examine the perturbative implications of
the geometric-arithmetic construction used to obtain
the completely positive filtered generator.
At fixed reservoir parameters and nonzero broadband
decay rate, $\tilde{\Gamma}_\alpha=\gamma_0+O(g^2)$,
so that
\begin{eqnarray}
\sqrt{\tilde{\Gamma}_\alpha\tilde{\Gamma}_\beta}
&=&
\frac{\tilde{\Gamma}_\alpha+\tilde{\Gamma}_\beta}{2}
+O(g^4).
\label{eq:GA_order}
\end{eqnarray}
The geometric-arithmetic construction therefore
preserves the diagonal dissipative coefficients exactly
and the real cross-channel coefficients through second
order.
However, omission of the imaginary cross-channel
contributions $\tilde S_\alpha-\tilde S_\beta$ introduces
an additional modification at order $g^2$.
Consequently, complete positivity does not, by itself,
guarantee second-order perturbative accuracy of the
filtered generator.
Its spectral accuracy is assessed independently through
comparison with the pseudomode benchmark.

\section{Stationary spectral overlap and dynamical pole shifts}
\label{app:poles}

The distinction between the linewidth-filtered coefficients
and the reservoir-induced modifications of the dipole
correlation modes can be illustrated within an isolated
upper-sideband approximation. 
We model a dressed-state coherence with uncoupled decay rate
$W_+$, coupled to the resonance amplitude with strength
$g_+=gc^2$, where $W_+$ is the intrinsic reference width,
equal to $W_+^{(0)}$ at leading perturbative order.
This two-mode model is illustrative and is not a
closed reduction of the full driven emitter--pseudomode
Liouvillian. 
In the absence of coupling, the two modes are characterized
by the complex eigenvalues
\begin{eqnarray}
\lambda_e = -W_++i\nu_+\,,\quad
\lambda_c = -\frac{\kappa}{2}+i\Delta_c.
\end{eqnarray}
Within this two-mode approximation, their coupled dynamics
is governed by the matrix
\begin{eqnarray}
\mathsf{M}
&=&
\begin{pmatrix}
\lambda_e & ig_+\\
ig_+ & \lambda_c
\end{pmatrix},
\end{eqnarray}
whose eigenvalues are
\begin{eqnarray}
\lambda_\pm
&=&
\frac{\lambda_e+\lambda_c}{2}
\pm
\sqrt{
\left(\frac{\lambda_e-\lambda_c}{2}\right)^2-g_+^2
}.
\label{eq:pole2}
\end{eqnarray}
For $\Delta_c=\nu_+$, the eigenvalues acquire distinct
oscillation frequencies when
$g_+>|\kappa/2-W_+|/2$.
This condition characterizes the splitting of the two
complex eigenvalues and does not, by itself, establish
the occurrence of spectrally resolved peaks.

Away from the degeneracy, where
$g_+\ll|\lambda_e-\lambda_c|$, expansion of
Eq.~\eqref{eq:pole2} to second order in $g_+$ yields
the shift of the emitter-like eigenvalue,
\begin{eqnarray}
\delta\lambda_e
 \simeq 
-\frac{g_+^2}{\lambda_e-\lambda_c}
=
-\frac{g_+^2}
{\kappa/2-W_++i(\nu_+-\Delta_c)}.
\label{eq:pole}
\end{eqnarray}
The pole shift thus involves the difference of the
uncoupled decay rates, $\kappa/2-W_+$, in contrast
to the sum $\kappa/2+W_+$ entering the linewidth-filtered
coefficient in Eq.~\eqref{eq:Kt}.
The latter characterizes the spectral overlap governing
incoherent excitation transfer \cite{Auffeves2010} and
enters the perturbative construction of the stationary
state in Sec.~\ref{sec:derivation}.
 
Within the two-mode approximation, the difference of decay
rates arises because the nondegenerate pole correction is
evaluated at the unperturbed emitter eigenvalue, rather
than at zero frequency in the stationary-state problem.
Equivalently, the backward propagation of nonstationary
operators in a time-local perturbative kernel compensates
part of the decay associated with their forward propagation.
This interpretation applies in the regime where a
nondegenerate expansion is valid and does not identify
all the poles of the full pseudomode Liouvillian.

For a resonance tuned to the upper sideband,
$W_+\ll\kappa/2$, and nondegenerate weak coupling
($g_+\ll|\lambda_e-\lambda_c|$), the perturbative
pole shift becomes
\begin{eqnarray}
\delta\lambda_e
&\simeq&
-\frac{2g_+^2}{\kappa}
\left(1+\mu+\mathcal O(\mu^2)\right),
\label{eq:pole_expansion}
\end{eqnarray} 
where $\mu=2W_+/\kappa$.
By contrast, the corresponding linewidth-filtered
overlap scale is proportional to
\begin{eqnarray}
\frac{g_+^2}{\kappa/2+W_+}
&=&
\frac{2g_+^2}{\kappa}
\left(1-\mu+\mathcal O(\mu^2)\right).
\label{eq:overlap_expansion}
\end{eqnarray}
Thus, the leading finite-linewidth correction enhances
the magnitude of the pole shift but suppresses the
stationary overlap coefficient.
Local sampling neglects this distinction by setting
$W_+=0$ in the corresponding denominators.
The two scales coincide in magnitude as $\mu\to0$,
whereas their leading linewidth corrections have
opposite signs. 
This illustrates why a linewidth-filtered stationary
coefficient need not improve the dynamical pole shift and
provides a physical interpretation of the advantage of
local sampling for sufficiently broad resonances.

Near $\mu=1$ and $\Delta_c=\nu_+$, the uncoupled
eigenvalues approach degeneracy, and the nondegenerate
perturbative expansion in Eq.~\eqref{eq:pole} breaks
down.
The coupled eigenvalues must then be determined from
Eq.~\eqref{eq:pole2}, which remains finite and accounts
for the hybridization of the two modes.
The stationary overlap coefficient, by contrast,
remains regular because it involves the sum
$\kappa/2+W_+$.

Consequently, linewidth filtering can accurately reproduce
the stationary population redistribution without reproducing
the reservoir-induced hybridization of the correlation
modes.
When coherent emitter--resonance coupling is sufficiently
weak relative to dissipative relaxation, the resulting
differences in the spectral profiles can remain small,
as demonstrated in Secs.~\ref{sec:rate} and
\ref{sec:maps}. 
This illustrative analysis clarifies the distinction between
stationary spectral overlap and dynamical mode hybridization
underlying the limitations of linewidth filtering. 

\section{Numerical methods and convergence}
\label{app:numerics}
\subsection{Numerical implementation and convergence}

All dynamical generators are represented as matrices acting
on vectorized density operators.
The connected dipole correlation function is evaluated
from the eigendecomposition of the corresponding generator,
\begin{eqnarray}
G_{\rm conn}^{(1)}(\tau)
&=&
\sum_k c_k e^{\lambda_k\tau},
\end{eqnarray}
where $\lambda_k$ are the contributing nonstationary
eigenvalues and $c_k$ are their associated amplitudes.
The spectrum is obtained by evaluating the one-sided
Fourier transform analytically,
\begin{eqnarray}
S(\omega)
&=&
\frac{1}{\pi}\operatorname{Re}
\sum_k
\frac{c_k}{i(\omega-\omega_L)-\lambda_k},
\end{eqnarray}
thereby avoiding numerical Fourier transformation.
The self-consistent linewidths of LF and the coherent
amplitude $\beta$ of LF+MF are determined iteratively,
with absolute convergence tolerances of
$10^{-13}\gamma_0$ and $10^{-12}$, respectively.

As an independent consistency check, we iterated
Eq.~\eqref{eq:W} with equal mixing of the previous widths
and their updated values, starting from either the
flat-reservoir linewidths or the secular linewidths
obtained with local sampling. For all 256 points of
Fig.~\ref{fig:maps}, both initializations converge to
widths agreeing within $10^{-13}\gamma_0$.
For LF+MF, we similarly tested iterations of $\beta$
at 13 logarithmically spaced linewidths per driving strength
($\kappa/\gamma_0=0.1$--$100$,
$\Omega/\gamma_0=2,5,10$, $\Delta=\Delta_c=0$,
$4g^2/\kappa=\gamma_0$), starting from either zero or
the mean-field correction evaluated with the OBE stationary
dipole. Both starting values yield amplitudes agreeing
within $10^{-12}$ when the converged widths are held fixed.
These checks assess the numerical stability of the sampled
fixed points without proving their uniqueness for all
parameters. 

The pseudomode Hilbert space is truncated to $N$ Fock
states, with $N$ increased from $8$ in increments of
$2$ until the stationary population of the highest
retained Fock state falls below $10^{-9}$.
Most parameter points require $N=8$, whereas narrow
resonances tuned to the drive frequency and stronger
coupling at small $\kappa$ require up to $N=16$.
Spectral convergence is independently assessed by
increasing the truncation from $N$ to $N+2$.
For the parameter map in Fig.~\ref{fig:maps}, this
additional test is performed for $g>1.2\gamma_0$.
The relative spectral distance between successive
truncations remains below $6\times10^{-9}$ in all
tested cases.

Spectral integrals are evaluated using the trapezoidal
rule on a composite frequency grid.
A uniform spacing of $0.0125\gamma_0$ is used within
$|\omega-\omega_L|\leq20\gamma_0$, supplemented by
600 geometrically spaced points on either side extending
to $|\omega-\omega_L|=200\gamma_0$.
For $\kappa<0.25\gamma_0$, additional points with spacing
$\kappa/20$ are included within $30\kappa$ of the
reservoir resonance frequency.
Extending the integration window to
$|\omega-\omega_L|\leq5000\gamma_0$ or reducing the
uniform grid spacing to $0.004\gamma_0$ changes the
spectral distances by less than $2\times10^{-5}$.
The line-resolved quantities in Table~\ref{tab:lines}
are evaluated using a finer grid with spacing
$0.002\gamma_0$, with peak positions refined by
parabolic interpolation.

The implementation is validated against the analytical
flat-reservoir results.
When pure dephasing is included, the same
dephasing dissipator is added to each generator, and LF
uses the self-consistent widths of Eq.~\eqref{eq:W_dephasing}. 
For $g=0$ and $\Delta=0$  without additional
pure dephasing, the stationary excited-state population
\begin{eqnarray}
\rho_{ee}^{\rm ss}
&=&
\frac{\Omega^2}{\gamma_0^2+2\Omega^2}
\end{eqnarray}
is reproduced to machine precision.
At $\Omega=10\gamma_0$, the computed correlation-mode
decay rates recover the central-line and sideband
FWHMs of $\gamma_0$ and $3\gamma_0/2$, respectively.

The second-order stationary-state correction
$\rho^{(2)}$ is obtained by solving
Eq.~\eqref{eq:rho2} subject to
$\operatorname{Tr}\rho^{(2)}=0$.
The reservoir-correlation integral entering
$\mathcal K$ is evaluated through the resolvent identity
\begin{eqnarray}
&&\int_0^\infty d\tau\,
e^{-(\kappa/2+i\Delta_c)\tau}
e^{\mathcal L_{\rm OBE}\tau}
\nonumber\\
&&\qquad =
\left[
\left(\frac{\kappa}{2}+i\Delta_c\right)
 \mathbb I_{\rm sup} 
-\mathcal L_{\rm OBE}
\right]^{-1},
\label{eq:numerical_resolvent}
\end{eqnarray}
where $\mathbb I_{\rm sup}$ denotes the identity
superoperator. 

The second-order stationary-state expansion is
verified for $\kappa=0.5\gamma_0$ and
$\Omega=\Delta_c=5\gamma_0$.
The trace distance between $\rho_0+\rho^{(2)}$ and
the exact stationary emitter state decreases from
$1.2\times10^{-3}$ at $g=0.2\gamma_0$ to
$1.3\times10^{-7}$ at $g=0.02\gamma_0$,
consistent with the leading $O(g^4)$ residual
of the perturbative expansion.

For $g=0.05\gamma_0$, the ratio of the stationary-state
error of $\LFz$ to that of BR decreases from $0.008$
to $0.0005$ as $\Omega=\Delta_c$ increases from
$5\gamma_0$ to $40\gamma_0$.
For a resonance tuned to the drive frequency
($\Delta_c=0$), the corresponding ratio decreases
from $0.21$ to $0.022$.
The improvement with increasing driving strength is
consistent with the resolved-triplet approximation
underlying the perturbative construction.

Violations of state positivity in BR are assessed
from the minimum eigenvalue of $\rho(t)$ for
$0\leq\gamma_0t\leq30$, starting from
$\rho(0)=|g\rangle\langle g|$.
The stationary dressed-state populations are evaluated
as $p_\pm=\langle\pm|\rho_{\rm ss}|\pm\rangle$,
with $\rho_{\rm ss}$ obtained in PM by tracing over
the pseudomode degrees of freedom.

\subsection{Supporting numerical comparisons}
 
Table~\ref{tab:eta} gives representative population-based
enhancements supporting Sec.~\ref{sec:rate}.
Table~\ref{tab:generator_details} summarizes additional
tests supporting Sec.~\ref{sec:CP}. The filtered Redfield
description uses Eq.~\eqref{eq:Redfield} with
$K_\alpha\to\tilde K_\alpha$. For the version applying
the geometric-arithmetic construction only to the
structured contribution, the dissipative part of LF is
replaced by
\begin{eqnarray}
\gamma_0\mathcal D[\sigma_-]\rho
&+&
\mathcal D[L_{\rm str}]\rho, 
\end{eqnarray}
where $L_{\rm str} = \sum_\alpha
\sqrt{\tilde\Gamma_\alpha-\gamma_0}\, A_\alpha,$
with $\tilde H_{\rm LS}$ retained. The secular OBE uses
$\gamma_0\sum_\alpha\mathcal D[A_\alpha]\rho$ in
place of $\gamma_0\mathcal D[\sigma_-]\rho$.

\begin{table}[!t] 
\begin{ruledtabular}
\setlength{\tabcolsep}{2.2pt}
\begin{tabular}{ccccccccc}
 & & \multicolumn{4}{c}{$\eta$}
 & \multicolumn{3}{c}{$(1+\mu)\eta_{\rm PM}$} \\
Point & $(1+\mu)^{-1}$ & PM & LF & $\LFz$ & BR
& $5\gamma_0$ & $10\gamma_0$ & $20\gamma_0$ \\
\hline
A & 0.816 & 0.572 & 0.586 & 0.634 & 0.653 & 0.70 & 0.88 & 0.96 \\
B & 0.541 & 0.438 & 0.468 & 0.498 & 0.872 & 0.81 & 0.94 & 0.97 \\
C & 0.242 & 0.209 & 0.225 & 0.234 & 0.966 & 0.87 & 0.94 & 0.96 \\
\end{tabular}
\end{ruledtabular}
\caption{ 
Population-based enhancement $\eta$ at points A, B, and C
for $\Omega=\Delta_c=5\gamma_0$, together with the ratio
$(1+\mu)\eta_{\rm PM}$ for three driving strengths.
The secular local-sampling prediction is $\eta=1$, while
$(1+\mu)^{-1}$ is the corresponding reference prediction
from linewidth filtering.}
\label{tab:eta}
\end{table}

\begin{table}[!t] 
\begin{ruledtabular}
\setlength{\tabcolsep}{3pt}
\begin{tabular}{p{0.44\columnwidth}p{0.50\columnwidth}}
Modification (reference) & Effect on $D_S$ \\
\hline
Filtered Redfield form (LF)
& $<1$ ($\Omega_R\geq5\gamma_0$);
  $\leq3.6$ ($\Omega=2\gamma_0$) \\
GA applied only to the structured contribution (LF)
& $\leq0.20$ (path);
  $-0.13$ to $0$ ($\mathcal R$) \\
Secular OBE (OBE)
& $34\%$ to $4.5\%$
  ($\Omega/\gamma_0=2$ to $40$) \\
\end{tabular}
\end{ruledtabular}
\caption{
Additional tests of the generator structure supplementing
Table~\ref{tab:ablation}. Changes in $D_S$ are in percentage
points unless absolute spectral errors are given; unsigned
bounds denote absolute changes. The path and $\mathcal R$
are defined in Table~\ref{tab:ablation}. Comparisons with
the filtered Redfield generator use the investigated
parameter scans of Sec.~\ref{sec:robust} restricted to
$\kappa\leq\gamma_0$. The secular OBE is compared with the
full OBE at $g=0$.
}
\label{tab:generator_details}
\end{table}

\bibliography{references}
\end{document}